\documentclass[universe,article,accept,pdftex,moreauthors]{Definitions/mdpi}

\firstpage{1}
\pubvolume{000}
\issuenum{000}
\articlenumber{000}
\pubyear{2026}
\copyrightyear{2026}
\datereceived{000}
\dateaccepted{000}
\datepublished{000}
\hreflink{TBD} % If needed use \linebreak
\DeclareUnicodeCharacter{2500}{\textemdash}

\usepackage{tcolorbox}
\usepackage{amsmath}

\pdfoutput=1

\Title{A Stochastic Framework for the Void Size Function}

\TitleCitation{A Stochastic Framework for the VSF}

\Author{Andrea Lapi $^{1,2,3,4}$\orcidA{}, Marta Corioni$^{1,2}$\orcidB{}, Balakrishna S. Haridasu$^{1,2,3}$\orcidC{}, Tommaso Ronconi$^{4}$\orcidD{}, and Luigi Danese $^{1,3}$\orcidE{}}

\AuthorCitation{Lapi, A.; Corioni, M.; Haridasu, B.S.; Ronconi, T; Danese, L.}

\address{$^{1}$ \quad Scuola Internazionale Superiore Studi Avanzati (SISSA), Physics Area, Via Bonomea 265, 34136 Trieste, Italy\\
$^{2}$ \quad Istituto Nazionale Fisica Nucleare (INFN), Sezione di Trieste, Via Valerio 2, 34127 Trieste, Italy
\\
$^{3}$ \quad Institute for Fundamental Physics of the Universe (IFPU), Via Beirut 2, 34014 Trieste, Italy\\
$^{4}$ \quad Istituto di Radio-Astronomia (IRA-INAF), Via Gobetti 101, 40129 Bologna, Italy}

\corres{Correspondence: lapi@sissa.it (A.L.); mcorioni@sissa.it (M.C.); sharidas@sissa.it (B.S.H.); tommaso.ronconi@inaf.it (T.R.); danese@sissa.it (L.D.)}

\abstract{We extend the stochastic framework by
\cite{Lapi2020,Lapi2021,Lapi2022} to describe the abundance and
large-scale clustering of cosmic voids. We promote the void peak height,
measuring the linear void-density threshold in units of the rms matter
fluctuations on the corresponding Lagrangian scale, to a stochastic degree
of freedom evolving in physical cosmic time. We further allow its diffusion
amplitude to depend on the probability density of the void population through
a parameter $\lambda$, providing a mean-field description of collective
effects. The associated nonlinear Fokker-Planck equation admits an analytic
stationary solution from which the void size function (VSF), large-scale bias,
and outer density profile follow. Its variational structure is associated
with a Tsallis-type non-extensive information entropy, recovering the
Boltzmann limit for $\lambda=1$, while normalization of the stationary
probability density naturally motivates the volume-conserving Vdn mapping
between Lagrangian and Eulerian radii. We test the model against ten independent simulations of $1\,(h^{-1}{\rm Gpc})^3$ each, identifying spherical underdensity voids over the nonlinear threshold range $\delta_{\rm v}\in[-0.8,-0.3]$. The stochastic solution provides a good description of the simulated VSFs over the fitted ranges with a mild state-dependent noise modulation; $\lambda$ approaches unity for deep voids and decreases toward shallower selections, producing an increasingly extended large-radius tail. The same VSF-calibrated posteriors predict the large-scale void bias and outer density profiles consistently with the simulation measurements. At fixed $\delta_{\rm v}\approx-0.3$, the stochastic parameters remain compatible between $z\approx0$ and $1$, supporting the stationary approximation over the explored interval. A complementary watershed analysis further indicates that the shallow-threshold tail is not primarily an artifact of spherical void selection. These results support probability-dependent diffusion as an economical effective population description of threshold-defined cosmic voids.}


\begin{document}

\section{Introduction}\label{sec|intro}

Voids are underdense regions of the matter field that occupy a large volume fraction of the late-time Universe and constitute
one fundamental component of the cosmic web
\cite{Gregory1978,Zeldovich1982,Bond1996,Tikhonov2006,Cautun2014,Szapudi2015}.
The low density, coherent outflows, and relatively simple dynamical
environment make them complementary to collapsed structures as probes of
structure formation, massive neutrinos, dark energy, gravity, and beyond standard model physics
\cite{Peebles2001,Benson2003,Lee2009,Biswas2010,vdW2011,Lavaux2012,
Li2012,Clampitt2013,Sutter2014,Massara2015,Yang2015,Achitouv2015,
Zivick2015,Hamaus2016,Pollina2016,Nadathur2017,Falck2018,Sahlen2018,
Kreisch2019,Chan2019,Schuster2019,Verza2019,Pisani2019,Contarini2019,
Contarini2022,Contarini2023,Wang2023,Boschetti2024,Song2024,Bromley2025,
Fernandez2025,Lester2025,Song2025,Ferlito2026,Moretti2026}.

A compact statistic routinely exploited to characterize the void population is the void size function (VSF), namely the
comoving number density of voids per logarithmic interval in radius. By
compressing the evolution of underdense regions into a one-point
abundance, the VSF has become a central ingredient of analytical, numerical,
and observational studies
\cite{Goldwirth1995,Sheth2004,Jennings2013,Ronconi2017,Ronconi2019,
Pisani2015,Contarini2019,Correa2021,Maksimova2021,Kreisch2022,
Contarini2022,Contarini2023,Verza2023,Verza2024,Song2024,Song2025}.
Its full cosmological exploitation, however, requires a theoretical description
that remains reliable across different density thresholds, void
definitions, tracer populations, and redshifts.

The standard analytical description of the VSF is based on the classic excursion set
theory. In the seminal paper by \cite{Sheth2004}, a void is associated
with a random walk executed by the linear density contrast as a function of the smoothed mass variance, which first crosses a
negative void barrier before having crossed a positive collapse barrier on a
larger scale. The first-crossing requirement accounts for the nesting of
smaller underdensities within larger ones, whereas the second barrier describes
the void-in-cloud process, removing underdense regions embedded within
large-scale overdensities that subsequently collapse and erase the void. The resulting abundance is naturally expressed in Lagrangian coordinates and must therefore be mapped
to the Eulerian radii measured in the evolved density field.  In the standard construction dubbed SVdW, a simple number-conserving mapping can assign an unphysical total volume to the void population. To overcome this problem, \cite{Jennings2013} introduced the volume-conserving or Vdn prescription, which substantially improves the agreement of the excursion set predictions with simulations, at least for spherical matter voids selected at the conventional shell-crossing nonlinear density contrast threshold $\delta_{\rm v}\approx-0.8$.

The connection between this idealized construction and practical void
catalogs is nevertheless non-trivial. There is no unique operational
definition of a cosmic void, and different algorithms identify populations with
diverse geometrical and dynamical properties
\cite{Colberg2008,Cautun2018}. Spherical underdensity methods define voids
through a prescribed enclosed-density threshold
\cite{Padilla2005,Ruiz2015,Banerjee2016}, whereas watershed methods identify
topological basins of the density field
\cite{Neyrinck2008,Sutter2015,Nadathur2019,Paz2023}. In the former case each
object is associated by construction with a definite density contrast; in the
latter, the effective radius of an irregular basin does not correspond to a
unique density level. The situation becomes still more complex for voids identified from catalogs of sparse halo or galaxy tracers, whose relation to matter
voids cannot in general be reduced to a simple deterministic bias mapping, and require an effective
barrier, a calibrated tracer-to-matter conversion, or a resizing procedure
based on the measured enclosed-density profile
\cite{Jennings2013,Chan2014,Sutter2014b,Pisani2015,Contarini2019,Contarini2023}.

A number of recent developments have extended the excursion set description of voids by
including correlated walks, peak constraints, and effective moving barriers
\cite{Musso2012,Musso2014,Paranjape2012,Verza2024}. In particular, \cite{Verza2024} calibrated an effective moving barrier against Lagrangian void populations and found its parameters to depend systematically on the adopted void-selection threshold. This additional freedom allows the excursion set framework to describe a substantially broader range of void abundances and Lagrangian density profiles than the simplest constant-barrier construction. These developments emphasize a general point that is particularly relevant here: void statistics depend sensitively on the adopted selection criterion, and their threshold dependence can be encoded through different effective descriptions.

In this work we explore a complementary framework for the VSF based on a stochastic process evolving in physical cosmic time. In contrast to effective-barrier approaches, the physical density threshold defining the void population is retained explicitly, while the additional freedom is assigned to the stochastic population dynamics. This approach was originally developed by \cite{Lapi2020,Lapi2021,Lapi2022} for the statistics of dark matter halos. In that framework, the characteristic mass, or equivalently the peak height of a proto-halo region, is promoted to a stochastic state variable whose probability density obeys a linear Fokker-Planck equation. The halo mass function then follows directly from the stationary solution, without invoking a first-crossing problem. A state-dependent modulation of the noise amplitude effectively captures unresolved environmental and nonlinear processes associated with hierarchical clustering, yielding halo mass functions in good agreement with $N$-body simulations.

Extending this construction to voids requires considering an interesting
dichotomy between the dynamics of individual regions and the statistical
evolution of the population. On the one hand, expanding matter voids are
progressively evacuated rather than virialized, suggesting that their
individual dynamics may be comparatively simple and that spherical expansion
can provide a useful zeroth-order description. On the other hand, void
populations are intrinsically subject to collective effects: expanding
underdensities share space with neighboring regions, and their statistical
evolution can be coupled through merging, exclusion, and competition for
volume. We represent the net impact of these processes through a mean-field
ansatz in which the stochastic forcing depends not only on the current
void-size state, but also on the probability density of the population in that
state, through a parameter $\lambda$. The resulting Fokker--Planck equation is
nonlinear and separates state-dependent noise modulation from
population-dependent diffusion. The case $\lambda=1$ recovers the linear
stochastic dynamics, whereas $\lambda\neq1$ introduces an explicit dependence
of the effective diffusion on the occupation of void-size state space.

The purpose of this work is twofold. First, we formulate the stochastic theory
for voids in terms of a nonlinear Fokker--Planck equation, derive its
stationary probability distribution, and obtain the Eulerian VSF, large-scale
void bias, and outer void--matter density profile. The parameter $\lambda$ controls the asymptotic character of the VSF at large radii: $\lambda=1$ yields the familiar Gaussian decline in peak height, $\lambda<1$ enhances diffusion in weakly occupied states and generates a more extended power-law tail, whereas $\lambda>1$ suppresses such diffusion and leads to a sharp cutoff at a finite radius. A volume-weighted interpretation of the probability measure
naturally motivates a volume-conserving mapping, yielding the Vdn form of the
Eulerian abundance. We also show that the variational structure of the
nonlinear Fokker-Planck equation is associated with a Tsallis-type
non-extensive information entropy.

Second, we test the theory on a controlled suite of numerical simulations in
which the nonlinear enclosed-density threshold defining the void population is
known by construction. We vary this threshold from the shallow regime
$\delta_{\rm v}\approx-0.3$ to the conventional shell-crossing value
$\delta_{\rm v}\approx-0.8$, thereby isolating how the statistics change with
void depth. We further examine
the redshift evolution of the shallow population, compare the predicted bias
and outer density profiles with measurements from the simulations that are not used in the VSF fit,
and assess the sensitivity of the results to the void selection method by using a watershed-based void construction.

We find that, as the selection becomes shallower, the simulated VSF develops an increasingly extended large-radius tail. Our stochastic framework provides a good description of the VSF at all thresholds, with only a mild state-dependent modulation of the noise and values of $\lambda<1$ that decrease systematically toward shallower selections, indicating progressively stronger probability-dependent diffusion. We also find no statistically compelling evolution of the stochastic parameters out to $z\lesssim1$. Finally, parameters calibrated solely on the VSF yield large-scale bias and outer density-profile predictions that are consistent with direct simulation measurements.

The paper is organized as follows. Section~\ref{sec|basics} presents the
theoretical formulation, including the stationary stochastic solution and the
predictions for the VSF, bias, and large-scale density profile.
Section~\ref{sec|numerics} describes the simulations, void catalogs,
estimators, and statistical inference. Section~\ref{sec|results} presents our
main results, while Section~\ref{sec|discussion} discusses their physical
interpretation and relation to excursion set approaches. Our conclusions are
summarized in Section~\ref{sec|conclusions}. Appendix~\ref{app|EST} reviews the
excursion set VSF, Appendix~\ref{app|watershed} presents the watershed comparison, and Appendix~\ref{app|entropy} details
the variational and entropy structure of the nonlinear Fokker-Planck equation considered in this paper.

Throughout this work we adopt the standard $\Lambda$CDM cosmology with parameters
from the \textit{Planck} mission \cite{Planck2020}.

\section{Theoretical formulation}\label{sec|basics}

We develop a stochastic description of void abundance and large-scale
clustering by extending the framework introduced by
\cite{Lapi2020,Lapi2021,Lapi2022} for dark matter halos. We first recall the
elements of the halo formulation relevant to this extension and then derive
the corresponding void statistics.

\subsection{Stochastic formulation for halos}\label{sec|halos}

The main idea of the stochastic approach by \cite{Lapi2020} is to describe the hierarchical clustering of gravitationally bound structures through a stochastic process evolving in physical cosmic time. Specifically, the characteristic mass of a proto-halo region is promoted to a fluctuating variable whose random evolution provides an effective description of the complex gravitational processes involved
in the hierarchical clustering. The associated probability distribution obeys a (linear) Fokker-Planck equation, from which the statistical abundance of the
halo population, namely the halo mass function, can be derived. This represents a change of perspective with respect to the canonical excursion set theory \cite{Press1974,Bardeen1986, Bond1991,Lacey1993,Maggiore2010,Musso2012,Verza2024}, where  the stochasticity lies in an abstract space: the density contrast executes a random walk as a function of the smoothed variance, and the halo mass function is associated to the distribution of first crossings through a (possibly moving, i.e. mass dependent) barrier.

In the stochastic framework, it is particularly convenient to express the evolution of the halo population in terms of the dimensionless variable 
\begin{equation}
\nu_{\rm h} \equiv \frac{\delta_{\rm c}^{\rm L}}{\sigma(M)\, D(t)}
\end{equation}
where $\delta_{\rm c}^{\rm L}\approx 1.686$ is the critical threshold for halo collapse extrapolated at present from linear perturbation theory, $D(t)$ is the growth factor of linear perturbations (normalized to unity at present), and 
\begin{equation}
\sigma^2(M)\equiv \frac{1}{(2\pi)^3}\, \int{\rm d}^3 \mathbf{k}\, P(k)\, \tilde{W}_{R}^2 (k)
\end{equation}
is the variance of the linear matter power spectrum $P(k)$ smoothed on the scale $R$ associated with the mass $M$ according to a Fourier-transformed window function $\tilde{W}_R$; any power spectrum and smoothing filter shapes can in principle be adopted in this framework. We recall that $\sigma(M)$ is an inverse, convex, slowly varying function of $M$, so that the mass range $M\in (0,\infty)$ is directly mapped into $\nu_{\rm h}\in (0,\infty)$. The dynamics of the system's state is postulated to obey the stochastic differential equation
\begin{equation}\label{eq|sde_halos}
\frac{{\rm d}\nu_{\rm h}}{{\rm d}t}=-\nu_{\rm h}\left|\frac{\dot{D}}{D}\right|+\frac{\nu_{\rm h}}{B_{\rm h}(\nu_{\rm h})}\left|\,\frac{\dot D}{D}\right|^{1/2}\eta(t),
\end{equation}
where $\eta(t)$ is a Gaussian white noise (in the Stratonovich sense) with ensemble-averaged properties
\begin{equation}
\langle\eta(t)\rangle = 0 \qquad \langle\eta(t)\eta(t')\rangle = 2\,\delta_{\rm D}(t-t')\; .
\end{equation}
The delta-correlated forcing should be understood as a Markovian
coarse-grained description of unresolved gravitational processes, rather than
as implying intrinsically memoryless microscopic dynamics. Its time dependence
is most naturally expressed in terms of the dimensionless stochastic clock
$d\tau\equiv|\dot D/D|\,dt$, which for monotonically growing $D(t)$ gives
$d\tau=d\ln D$. The factor $|\dot D/D|^{1/2}$ then implements the standard
Brownian rescaling, so that deterministic increments accumulate as $d\tau$
while stochastic increments scale as $\sqrt{d\tau}$. The white-noise
approximation further assumes that correlations in the unresolved dynamics
decay on timescales short compared with
$t_D\equiv|\dot D/D|^{-1}$; appreciable memory on this timescale would require
a non-Markovian generalization (see Section 4 in \cite{Lapi2020} for a modeling attempt in this direction).

The function $B_{\rm h}(\nu_{\rm h})$ controls the dependence of the stochastic forcing on the state of the system. In particular, for $B_{\rm h}(\nu_{\rm h})=\nu_{\rm h}$ the stochastic forcing becomes independent of $\nu_{\rm h}$, and the variable $\nu_{\rm h}$ follows an Ornstein-Uhlenbeck process with additive noise. Conversely, $B_{\rm h}(\nu_{\rm h})\neq\nu_{\rm h}$ generates a genuinely multiplicative process, for which the effective diffusion coefficient $\mathcal D_{\rm eff}=(\nu_{\rm h}/B_{\rm h})^2$ depends on the current state of the system (from the Kramers-Moyal analysis of the Langevin-type Equation \ref{eq|sde_halos} , the effective diffusion coefficient $\mathcal{D}_{\rm eff}$ is just the square of the term multiplying the noise $\eta$; see \cite{Risken1989,Lapi2020}). A convenient parameterization reads
\begin{equation}\label{eq|Bnu_halo}
B_{\rm h}(\nu_{\rm h}) = \sqrt{q_{\rm h}}\,\nu_{\rm h}\,\left[1+\frac{\beta_{\rm h}}{(\sqrt{q_{\rm h}}\,\nu_{\rm h})^{2\gamma_{\rm h}}}\right]
\end{equation}
with $(q_{\rm h},\beta_{\rm h},\gamma_{\rm h})$ constants to be set by comparison of the theoretical halo mass function with $N$-body simulations. 
The above shape is somewhat inspired from the excursion set theory, where a function of the same form is used to model a moving barrier as originating from a mass-dependent collapse threshold. However, in the present stochastic framework $B_{\rm h}(\nu_{\rm h})$ has a more direct interpretation as a parametrization of the scale and redshift dependence of the stochastic forcing; therefore it should not be identified with a physical collapse barrier, and alternative functional forms may in principle be considered.

The probability density ${\mathcal P}_{\rm h}(\nu_{\rm h},t)$ associated with Equation (\ref{eq|sde_halos}) may be found by solving the corresponding Fokker-Planck equation \cite{Risken1989,Paul2013,Lapi2020}, which can be written in the form of a continuity equation: 
\begin{equation}\label{eq|fokker_halo}
\partial_t\mathcal{P}_{\rm h} = \left|\frac{\dot D}{D}\right|\,\partial_{\nu_{\rm h}} \mathcal{J}_{\rm h}\qquad \mathcal{J}_{\rm h}(\nu_{\rm h}) = \frac{\nu_{\rm h}}{B_{\rm h}}\partial_{\nu_{\rm h}}\left(\frac{\nu_{\rm h}}{B_{\rm h}}\, \mathcal{P}_{\rm h}\right) + \nu_{\rm h} \mathcal{P}_{\rm h}\; .
\end{equation}
The boundary conditions restrict the support to positive masses
$\mathcal P_{\rm h}(\nu_{\rm h}<0,t)=0$, require decay at large peak height
$\mathcal P_{\rm h}(\nu_{\rm h}\rightarrow\infty,t)=0$, and impose
vanishing boundary flux $\mathcal J_{\rm h}(0,t)=0$ so that
probability is conserved.
Having solved the Fokker-Planck equation for $\mathcal{P}_{\rm h}(\nu_{\rm h},t)$, the halo mass function just follows from
\begin{equation}\label{eq|massfunc_halo}
\frac{{\rm d}n_{\rm h}}{{\rm d}M_{\rm h}} = \frac{\bar\rho}{M_{\rm h}}\, \mathcal{P}_{\rm h}(M_{\rm h},t) = \frac{\bar\rho}{M_{\rm h}^2}\, \nu_{\rm h}\, \mathcal{P}_{\rm h}(\nu_{\rm h},t)\, \left|\frac{{\rm d}\ln\nu_{\rm h}}{{\rm d}\ln M_{\rm h}}\right|\; ,
\end{equation}
where $\bar\rho$ is the mean comoving matter density. Thus in our stochastic approach there is no need to compute first crossing distributions like in the standard excursion set theory; the mass function is just the probability density for a halo to have a mass in the range $[M_{\rm h},M_{\rm h}+{\rm d}M_{\rm h}]$, normalized by the comoving volume $M_{\rm h}/\bar\rho$. Notice that what is routinely called the multiplicity function $f_{\rm h}(\nu)$ can just be identified with $f_{\rm h}(\nu)\equiv\nu_{\rm h}\,\mathcal{P}_{\rm h}(\nu)$ in the stochastic approach.  

In the stationary limit $\partial_t\mathcal{P}_{\rm h} = 0$ the solution $\mathcal{P}_{\rm h}=\bar{\mathcal{P}_{\rm h}}(\nu_{\rm h})$ of the Fokker-Planck equation reads
\begin{equation}\label{eq|stationary_halo}
\bar{\mathcal P_{\rm h}}(\nu_{\rm h})={\mathcal A}_{\rm h}\frac{B_{\rm h}(\nu_{\rm h})}{\nu_{\rm h}}
\exp\left[-\int_{0}^{\nu_{\rm h}} {\rm d}\nu_{\rm h}'\,\frac{B_{\rm h}^2(\nu_{\rm h}')}{\nu_{\rm h}'}\right],
\end{equation}
where ${\mathcal A}_{\rm h}$ is fixed by
$\int_0^\infty {\rm d}\nu_{\rm h}\,\bar{\mathcal P}_{\rm h}=1$.
In particular, for the simplest choice $B_{\rm h}(\nu_{\rm h})=\nu_{\rm h}$, one obtains
$\bar{\mathcal P}_{\rm h}(\nu_{\rm h})=\sqrt{2/\pi}\, e^{-\nu_{\rm h}^2/2}$ so that the associated abundance from Equation~(\ref{eq|massfunc_halo}) reduces to the canonical Press-Schechter mass function. More general choices of $B_{\rm h}(\nu_{\rm h})$ like the one in Equation (\ref{eq|Bnu_halo}) modify the stochastic diffusion in a scale-dependent fashion and allow the resulting stationary distribution to reproduce the halo mass functions measured in numerical simulations \cite{Tinker2008,Bhattacharya2011,Shirasaki2021,Zheng2026} over an extended mass and redshift range \cite{Lapi2020}. 

The conditional mass function and the large-scale bias can be also formulated in this framework \cite{Lapi2021}. A further development presented by
\cite{Lapi2022} has been focused on the full time-dependent solution of the Fokker-Planck equation. In this formulation, the so called `universality' of the
mass function corresponds to the regime in which the probability distribution has relaxed toward its stationary state.
Conversely, departures from universality can arise whenever the stochastic process retains memory of its initial condition since it has not yet attained stationarity. This provides a natural physical interpretation for the redshift dependence of the halo mass
function parameters, as measured in some $N$-body simulations \cite{Tinker2008,Shirasaki2021}.

In the following we extend the stochastic description for collapsing halos to underdense regions and investigate whether the abundance and large-scale clustering of cosmic voids can be described within a similar formalism. 

\subsection{Stochastic formulation for voids} \label{sec|voids}

The basic philosophy to describe the statistics of voids via a stochastic formalism is unchanged, with the exceptions that the natural characteristic scale is a radius rather than a mass, and the relevant linear threshold corresponds to expansion of an underdensity rather than collapse of an overdensity. We therefore introduce the void analogue of the halo peak height
\begin{equation}\label{eq|nu_void}
\nu_{\rm v}\equiv \frac{|\delta_{\rm v}^{\rm L}|}{\sigma(R_{\rm L})\,D(t)} ,
\end{equation}
where $R_{\rm L}$ denotes the Lagrangian radius of the underdense
region, $\sigma(R_{\rm L})$ is the rms amplitude of the linear matter
density field smoothed on that scale, and
$\delta_{\rm v}^{\rm L}<0$ is the linearly extrapolated density contrast threshold characterizing the void population.  The physical meaning of $\delta_{\rm v}^{\rm L}$ depends on the void definition. For catalogs constructed by selecting underdense regions
at a prescribed nonlinear matter density threshold $\delta_{\rm v}$, then
$\delta_{\rm v}^{\rm L}$ is fixed by the adopted spherical-evolution mapping.
Conversely, watershed void finders do not associate each detected basin with a unique spherical density threshold. In that case one should
regard $\delta_{\rm v}^{\rm L}$ as an effective quantity relating the operationally defined void population to the stochastic coordinate $\nu_{\rm v}$.

The explicit time dependence of $\nu_{\rm v}$ at fixed $R_{\rm L}$ is
$d\ln\nu_{\rm v}/dt=-\dot D/D$, but this should not be interpreted as an
equation for the physical radius evolution of an individually tracked void.
The stochastic dynamics introduced below instead describes the redistribution
of the population in $\nu_{\rm v}$ state space. The smooth expansion from a
Lagrangian scale $R_{\rm L}$ to the corresponding Eulerian radius $R$ is
treated separately through the spherical-evolution mapping, while departures
from this idealized evolution induced by environmental and collective processes
are coarse-grained into the multiplicative nature of the stochastic forcing.

Starting from Equation~(\ref{eq|sde_halos}), the simplest stochastic extension
to voids would consist of replacing the halo variable $\nu_{\rm h}$ with
$\nu_{\rm v}$. Here we introduce an additional ingredient by allowing the
stochastic forcing to depend explicitly on the probability density of the void
population. Specifically, we adopt the local power-law dependence
$\mathcal{P}_{\rm v}^{(\lambda-1)/2}$ as a minimal one-parameter mean-field
description of occupation-dependent diffusion in void-size state space. This ansatz is not intended as a unique constitutive relation for the stochastic dynamics, but it has some nice and simple properties: it introduces a single additional dimensionless parameter; it continuously recovers the linear Fokker-Planck dynamics for $\lambda\rightarrow 1$; it provides a scale-free local dependence without requiring an additional characteristic probability scale; it connects to a well-studied class of probability-dependent nonlinear diffusion equations 
\cite{Plastino1993,Tsallis1996,Borland1998,Schwammle2007,Arenas2014}.
The resulting stochastic differential equation reads
\begin{equation}\label{eq|sde_void}
\frac{{\rm d}\nu_{\rm v}}{{\rm d}t}=-\nu_{\rm v}\left|\frac{\dot D}{D}\right|+\frac{\nu_{\rm v}}{B_{\rm v}}\left|\frac{\dot D}{D}\right|^{1/2}{\mathcal P}_{\rm v}^{(\lambda-1)/2}\,\eta(t)~.
\end{equation}
The white-noise forcing and its time normalization are inherited from the
Markovian stochastic prescription introduced in the previous Section; the new
ingredient is the explicit dependence of its amplitude on the population
probability density. For $\lambda=1$ the equation reduces to the linear stochastic dynamics discussed in Section~\ref{sec|halos}, whereas for $\lambda\neq 1$ the stochastic evolution depends explicitly on how the void population is distributed across size space. A sample path of this effective process should therefore not be identified with the merger-tree history of an individually tracked void: the Fokker-Planck description is formulated at the population level, with $\nu_{\rm v}$ labeling the instantaneous void-size state. At fixed $\delta_{\rm v}^{\rm L}$ and cosmic time, different values of $\nu_{\rm v}$ correspond one-to-one to different Lagrangian scales, so that the stochastic term describes a redistribution of the population among such states rather than the physical radius evolution of a single object. Environmental tides, anisotropic expansion, boundary rearrangements, merging, exclusion, and competition for volume can all contribute to this coarse-grained redistribution. The dependence on $\mathcal{P}_{\rm v}$ is intended to capture their collective population-level contribution in a mean-field sense, with $\lambda$ controlling the strength and character of this occupation-dependent diffusion.

The second ingredient entering Equation~(\ref{eq|sde_void}) is the
function $B_{\rm v}(\nu_{\rm v})$. As discussed for halos, this quantity
regulates the state dependence of the stochastic forcing. We adopt the
same general form
\begin{equation}\label{eq|Bnu_void_general}
B_{\rm v}(\nu_{\rm v})
=
\sqrt{q_{\rm v}}\,\nu_{\rm v}
\left[
1+
\frac{\beta_{\rm v}}
{\left(\sqrt{q_{\rm v}}\,\nu_{\rm v}\right)^{2\gamma_{\rm v}}}
\right]~,
\end{equation}
where $q_{\rm v}$ controls the overall normalization of the stochastic
modulation, $\beta_{\rm v}$ sets the amplitude of its small-$\nu_{\rm v}$
correction, and $\gamma_{\rm v}$ regulates how rapidly the asymptotic
large-$\nu_{\rm v}$ regime is approached. For the threshold-defined matter
catalogs studied here, we fix $q_{\rm v}=1$. A departure
$q_{\rm v}\neq1$ would introduce an effective rescaling of the peak-height
scale entering the stochastic modulation through
$\sqrt{q_{\rm v}}\nu_{\rm v}$, and would therefore be partly degenerate with
a rescaling of the linear void threshold $\delta_{\rm v}^{\rm L}$. While such
a freedom can be useful for halos, where an effective collapse threshold may
encode departures from spherical dynamics, here $\delta_{\rm v}^{\rm L}$ is
fixed by the nonlinear density threshold used to define the void catalog.
Allowing $q_{\rm v}$ to vary would therefore weaken this direct physical
calibration. We consequently set $q_{\rm v}=1$, so that
$B_{\rm v}/\nu_{\rm v}\rightarrow1$ for $\nu_{\rm v}\rightarrow\infty$.
This asymptotic behavior is physically reasonable for large voids, for
which spherical expansion is expected to provide an increasingly useful
zeroth-order description, while departures from it are allowed toward smaller
$\nu_{\rm v}$, where tidal interactions, void-in-cloud effects, and
non-spherical evolution can become relevant. We stress that alternative
forms of the stochastic modulation $B_{\rm v}$ can be adopted, and therefore we
retain a general expression in the analytic developments below whenever
possible.

The roles of $B_{\rm v}$ and $\lambda$ are therefore complementary.
This is best understood by considering the effective diffusion coefficient
of the stochastic dynamics,
\begin{equation}
{\mathcal D}_{\rm eff}
=\left(\frac{\nu_{\rm v}}{B_{\rm v}}\right)^2
{\mathcal P}_{\rm v}^{\,\lambda-1}~.
\end{equation}
Thus $B_{\rm v}$ describes how the stochastic forcing changes with the
state, or equivalently with void size, whereas $\lambda$ controls how
the same forcing depends on the statistical occupation of that state.
In particular, for $\lambda<1$ the factor
$\mathcal{P}_{\rm v}^{\lambda-1}$ enhances the effective diffusivity where
the population probability is small, favoring the occupation of the
high-$\nu_{\rm v}$ tail of the VSF and increasing the abundance of large, rare voids. Conversely, for $\lambda>1$ the same factor reduces the effective
diffusion in weakly occupied parts of void-size space, suppressing the
high-$\nu_{\rm v}$ tail of the VSF and originating, as shown below, a sharp cutoff at a finite radius. The linear-diffusion case $\lambda=1$
separates these two qualitatively different behaviors.
The clearly distinct roles of $B_{\rm v}$ and $\lambda$ in the above formulation allow us to test whether departures from the simplest void abundance are driven primarily by state-dependent stochastic modulation, by collective nonlinear diffusion, or by a combination of both.

We emphasize that $\mathcal P_{\rm v}(\nu_{\rm v})$ is an occupation probability in void-size state space, not the spatial number density of neighboring voids. The dependence of ${\mathcal D}_{\rm eff}$ on $\mathcal P_{\rm v}$ should therefore be interpreted as a local mean-field closure in $\nu_{\rm v}$, which coarse-grains the net effect of collective processes rather than resolving their detailed spatial or cross-scale couplings. More general nonlocal closures, in which the diffusion coefficient depends functionally on the distribution over a range of $\nu_{\rm v}$, would be required to describe explicit couplings between different void sizes.

Because the stochastic amplitude in Equation (\ref{eq|sde_void})
depends explicitly on ${\mathcal P}_{\rm v}$, the stochastic differential
equation must be solved together with its mean-field probability
evolution. This introduces nonlinearities in the mean-field description, resulting in a Fokker-Planck equation of the form (for a derivation, see \cite{Plastino1993,Tsallis1996,Borland1998,Schwammle2007,Arenas2014}):
\begin{equation}\label{eq|fokker_void}
\partial_t{\mathcal P}_{\rm v}(\nu_{\rm v},t)=\left|\frac{\dot D}{D}\right|\partial_{\nu_{\rm v}}{\mathcal J}_{\rm v}(\nu_{\rm v},t)\qquad
{\mathcal J}_{\rm v}= {\mathcal P}_{\rm v}^{(\lambda-1)/2} \frac{\nu_{\rm v}}{B_{\rm v}(\nu_{\rm v})} \partial_{\nu_{\rm v}}
\left[ {\mathcal P}_{\rm v}^{(\lambda-1)/2} \frac{\nu_{\rm v}}{B_{\rm v}(\nu_{\rm v})} {\mathcal P}_{\rm v}\right]+ \nu_{\rm v}{\mathcal P}_{\rm v}\; .
\end{equation}
Analogously to the halo case, this must be supplemented by the boundary conditions
${\mathcal P}_{\rm v}(\nu_{\rm v}<0,t)={\mathcal P}_{\rm v}(\nu_{\rm v}\rightarrow\infty,t)={\mathcal J}_{\rm v}(0,t)=0$
and by the normalization constraint
$\int_0^\infty{\rm d}\nu_{\rm v}\,{\mathcal P}_{\rm v}(\nu_{\rm v},t)=1$.

\subsection{Stationary solution}\label{sec|stationary}

Here we restrict our analysis to stationary solutions of the nonlinear
Fokker-Planck equation. In the present framework, stationarity refers to the
probability distribution in the rescaled state variable $\nu_{\rm v}$, in
which the explicit cosmological evolution associated with the linear growth
factor has already been absorbed. It therefore does not imply that individual
voids cease to evolve physically. Rather, it amounts to assuming that the
shape of the population distribution in $\nu_{\rm v}$ space is approximately
time independent over the regime of interest. To find the stationary solution we therefore set $\mathcal{P}_{\rm v}(\nu_{\rm v},t)=\bar{\mathcal{P}_{\rm v}}(\nu_{\rm v})$ with $\partial_t\, \bar{\mathcal{P}_{\rm v}}=0$, for which the boundary condition $\mathcal{J}_{\rm v}=0$ implies:
\begin{equation}
\bar{\mathcal{P}_{\rm v}}^{(\lambda-1)/2}\,\cfrac{\nu}{B_{\rm v}}\,\cfrac{{\rm d}}{{\rm d}\nu_{\rm v}}\,
\left[\bar{\mathcal{P}_{\rm v}}^{(\lambda-1)/2}\,\cfrac{\nu_{\rm v}}{B_{\rm v}}\,\bar{\mathcal{P}_{\rm v}}\right] +\nu_{\rm v}\,\bar{\mathcal{P}_{\rm v}}=0~.
\end{equation}
Expanding the derivative one can recast the above in the form
\begin{equation}
\bar{\mathcal{P}_{\rm v}}^\lambda\,\cfrac{\nu_{\rm v}}{B_{\rm v}}\,\cfrac{{\rm d}}{{\rm d}\nu_{\rm v}}\,
\left(\cfrac{\nu_{\rm v}}{B_{\rm v}}\right)+\cfrac{\lambda+1}{2}\,\left(\cfrac{\nu_{\rm v}}{B_{\rm v}}\right)^2\,\bar{\mathcal{P}_{\rm v}}^{\lambda-1}\,\cfrac{{\rm d}}{{\rm d}\nu_{\rm v}}\, \bar{\mathcal{P}_{\rm v}} +\nu_{\rm v}\,\bar{\mathcal{P}_{\rm v}}=0~.
\end{equation}
We now apply the transformation $w\equiv \bar{\mathcal{P}_{\rm v}}^{\lambda-1}$ that makes the equation for $w$ linear
\begin{equation}
\cfrac{{\rm d}}{{\rm d}\nu_{\rm v}}\,w -2\,\cfrac{1-\lambda}{1+\lambda}\,w\,\cfrac{{\rm d}}{{\rm d}\nu_{\rm v}}\,\ln\left(\cfrac{\nu_{\rm v}}{B_{\rm v}}\right)-2\,\cfrac{1-\lambda}{1+\lambda}\, \cfrac{B_{\rm v}^2}{\nu_{\rm v}}=0~,
\end{equation}
and easily solvable via standard methods. Reverting then to the original variable one eventually finds the analytic solution
\begin{equation}\label{eq|fokkersol_nonlinear}
\bar{\mathcal{P}}_{\rm v}(\nu_{\rm v})= \mathcal{A_{\rm v}}\,\left[\cfrac{B_{\rm v}(\nu_{\rm v})}{\nu_{\rm v}}\right]^{2/(1+\lambda)}\,\left\{1+
2\,\cfrac{1-\lambda}{1+\lambda}\,\mathcal{A_{\rm v}}^{1-\lambda}\,
\int_0^{\nu_{\rm v}}{\rm d}\nu_{\rm v}'\, \nu_{\rm v}' \left[\cfrac{B_{\rm v}(\nu_{\rm v}')}{\nu_{\rm v}'}\right]^{4/(1+\lambda)}\right\}^{-1/(1-\lambda)}~,
\end{equation}
where $\mathcal{A}_{\rm v}$ is a normalization constant such that
$\int_0^\infty{\rm d}\nu_{\rm v}\,
\bar{\mathcal{P}}_{\rm v}(\nu_{\rm v})=1$.
Notice that for $\beta_{\rm v}>0$ and $\gamma_{\rm v}>0$ the divergence at
small $\nu_{\rm v}$ is integrable provided that
$\gamma_{\rm v}<(1+\lambda)/4$; for $\beta_{\rm v}=0$,
$\gamma_{\rm v}$ drops out. For $\lambda>1$, the quantity in curly brackets decreases with $\nu_{\rm v}$ and vanishes at a finite value
$\nu_{\rm max}$. In this regime the solution is understood in the
positive-part sense, with
$\bar{\mathcal P}_{\rm v}=0$ for $\nu_{\rm v}>\nu_{\rm max}$.
Thus $\lambda<1$, $\lambda=1$, and $\lambda>1$ correspond respectively
to power-law, Gaussian, and compact-support asymptotic behaviors.

The above Equation provides a closed-form stationary solution for the adopted nonlinear stochastic dynamics with a general state-dependent modulation $B_{\rm v}(\nu_{\rm v})$. When $B_{\rm v}(\nu_{\rm v})=\nu_{\rm v}$ the expression simplifies to 
\begin{equation}\label{eq|fokkersol_easy}
\bar{\mathcal{P}}_{\rm v}(\nu_{\rm v})\approx \mathcal{A}_{\rm v}\,\left[1+
\cfrac{1-\lambda}{1+\lambda}\,\mathcal{A}_{\rm v}^{1-\lambda}\, \nu_{\rm v}^2\right]^{-1/(1-\lambda)}~.
\end{equation}
from which it is easily seen that as $\lambda\rightarrow 1$ the Press \& Schechter expression $\bar{\mathcal{P}}_{\rm v}\approx \mathcal{A}_{\rm v}\,e^{-\nu_{\rm v}^2/2}$ is recovered.

Now that the stationary solution is known, we can compute two interesting quantities. The first is the mean effective diffusion coefficient averaged over the stochastic population:
\begin{equation}\label{eq|Deff}
\langle\mathcal{D}_{\rm eff}\rangle\equiv \int{\rm d}\nu_{\rm v}\,\mathcal{P}_{\rm v}\, \mathcal{D}_{\rm eff} =  \int{\rm d}\nu_{\rm v}\, \left(\frac{\nu_{\rm v}}{B_{\rm v}}\right)^2\, \mathcal{P}_{\rm v}^{\lambda}
\end{equation}
This renders the combination/competition between the multiplicative modulation of the noise expressed by $B_{\rm v}$ vs. the nonlinear collective effects expressed by $\lambda$. Note that for additive and linear noise with $B_{\rm v}=\nu_{\rm v}$ and $\lambda=1$ one has just $\langle\mathcal{D}_{\rm eff}\rangle = \int{\rm d}\nu_{\rm v}\, \mathcal{P}_{\rm v}=1$. The second quantity is the information entropy associated to the stochastic population, which is computed (with an instructive though somewhat lengthy calculation) in Appendix \ref{app|entropy}. It turns out to be of the Tsallis non-extensive form
\begin{equation}\label{eq|entropy}
S_\lambda = \frac{\int{\rm d}\nu_{\rm v}\, \mathcal{P}_{\rm v}^\lambda-1}{1-\lambda}~,
\end{equation}
which is generated by nonlinear collective effects associated with $\lambda$; when $\lambda=1$ the usual Boltzmann entropy $S_\lambda = -\int{\rm d}\nu_{\rm v}\, \mathcal{P}_{\rm v}\, \ln \mathcal{P}_{\rm v}\equiv S_{\rm B}$ is recovered.

Two remarks are in order. First, normalizability of the VSF does not guarantee finiteness of these quantities. For $\lambda<1$, one has $\bar{\mathcal P}_{\rm v}^{\lambda}\propto \nu_{\rm v}^{-2\lambda/(1-\lambda)}$ at large $\nu_{\rm v}$, so that the full-domain $S_\lambda$ and $\langle\mathcal D_{\rm eff}\rangle$ are finite
only for $\lambda>1/3$. For $\lambda>1$, instead, the stationary distribution
has compact support and no large-$\nu_{\rm v}$ convergence condition arises.
Second, for $B_{\rm v}=\nu_{\rm v}$ and finite
integrals, the exact identity holds:
\begin{equation}\label{eq|diffusion_entropy}
\langle\mathcal D_{\rm eff}\rangle=1+(1-\lambda)S_\lambda~.
\end{equation}

\subsection{Void size function}\label{sec|VSF}

For a population of voids with Lagrangian volumes $V_{\rm L} = 4\pi\, R_{\rm L}^3/3$ the quantity $\mathcal{P}_{\rm v}(R_{\rm L},t)\,{\rm d}R_{\rm L}$ represents the fraction of cosmic volume contained in voids with sizes in the range $[R_{\rm L},R_{\rm L}+{\rm d}R_{\rm L}]$. Then the void size function in Lagrangian space is just 
\begin{equation}
\frac{{\rm d}n_{\rm v}^{\rm L}}{{\rm d}R_{\rm L}} = \frac{P_{\rm v}(R_{\rm L},t)}{V_{\rm L}}\; ,
\end{equation}
and transforming to our state variable $\nu_{\rm v}$ we get
\begin{equation}\label{eq|VSF_L}
\frac{{\rm d}n_{\rm v}^{\rm L}}{{\rm d}\ln R_{\rm L}} = \frac{\nu_{\rm v}\,\bar{\mathcal{P}_{\rm v}}}{V_{\rm L}(R_{\rm L})}\, \frac{{\rm d}\ln \nu_{\rm v}}{{\rm d}\ln R_{\rm L}}\; .
\end{equation}

A noteworthy feature of Equation~(\ref{eq|VSF_L}) is that the normalization of the stochastic probability distribution has a direct volume-conserving interpretation since
\begin{equation} \label{eq|VSF_norm}
\int {\rm d}\ln R_{\rm L}\, V_{\rm L}(R_{\rm L}) \frac{{\rm d}n_{\rm v}^{\rm L}}{{\rm d}\ln R_{\rm L}} = \int_0^\infty {\rm d}\nu_{\rm v}\, \bar{\cal P}_{\rm v}(\nu_{\rm v})=1\; 
\end{equation} 
must hold by definition of $\bar{\mathcal{P}}_{\rm v}$.
Thus, within the present stochastic construction, the normalized probability density naturally describes a volume-weighted population in Lagrangian void-size space. This observation also suggests the appropriate mapping of the abundance into Eulerian space. Specifically, we use the well-known conversion between a Lagrangian $R_{\rm L}$ and an Eulerian radius $R$ from the spherical collapse model \cite{Bernardeau1994,Jennings2013}
\begin{equation}\label{eq|R_L}
\frac{R_{\rm L}}{R} = \left(1-\frac{\delta_{\rm v}^{\rm L}}{C}\right)^{-C/3}\approx (1+\delta_{\rm v})^{1/3}
\end{equation}
with $C\approx 1.594$. Then requiring to preserve the normalization expressed by Equation (\ref{eq|VSF_norm}) yields
\begin{equation}\label{eq|VSF_E}
\frac{{\rm d}n_{\rm v}}{{\rm d}\ln R} = \left.\frac{\nu_{\rm v}\,\bar{\mathcal{P}_{\rm v}}}{V(R)}\, \frac{{\rm d}\ln \nu_{\rm v}}{{\rm d}\ln R_{\rm L}}\right|_{R_{\rm L}(R)}\; .
\end{equation}
This is precisely the outcome of the volume-conserving Vdn prescription introduced by \cite{Jennings2013}. In the standard SVdW excursion set construction, this constitutes an additional
assumption applied to the Lagrangian first-crossing distribution in order to
avoid the excessive volume fraction produced by a number-conserving spherical
mapping (see Appendix~\ref{app|EST}). Such a difficulty is not generic to all excursion set formulations: modified Lagrangian VSF, such as that obtained from the effective-barrier approach of \cite{Verza2024}, can instead be consistently combined with number-conserving mappings. In the present stochastic framework, the volume-conserving form follows naturally from the volume-weighted interpretation of ${\cal P}_{\rm v}$ and its normalization as a probability density.

\subsection{Large-scale void bias}\label{sec|Void_bias}

The stochastic formalism also provides a prediction for the large-scale clustering bias of the void population. We derive it by
means of a peak-background split argument \cite{Mo1996,Sheth1999}, considering the response of the Lagrangian void abundance to a sufficiently long-wavelength background
perturbation $\delta_{\rm b}^{\rm L}$. Following the standard peak-background-split prescription, we assume that, at linear order, the long-wavelength perturbation acts by shifting the local void threshold while leaving the constitutive parameters of the abundance model unchanged. Thus $\beta_{\rm v}$, $\gamma_{\rm v}$, and $\lambda$ are held
fixed, together with the normalization of the corresponding stationary
solution, while $\overline{\mathcal P}_{\rm v}$ responds through the shifted
peak-height variable $\nu_{\rm v}$.

In the presence of a background perturbation, the local void
threshold is therefore shifted according to
$\delta_{\rm v}^{\rm L}\rightarrow
\delta_{\rm v}^{\rm L}-\delta_{\rm b}^{\rm L}$,
where $\delta_{\rm v}^{\rm L}<0$ is retained as a signed quantity. At fixed
Lagrangian scale $R_{\rm L}$, the stochastic variable $\nu_{\rm v}$ then
responds as
\begin{equation}
\left.\frac{\partial\ln\nu_{\rm v}}{\partial\delta_{\rm b}^{\rm L}}\right|_{\delta_{\rm b}^{\rm L}=0}=-\frac{1}{\delta_{\rm v}^{\rm L}}
\end{equation}
The corresponding linear Lagrangian bias is thus
\begin{equation}\label{eq|bias_L}
b_{\rm v}^{\rm L}(\nu_{\rm v}) \equiv\left.
\frac{\partial}{\partial\delta_{\rm b}^{\rm L}} \ln\left(\frac{{\rm d}n_{\rm v}^{\rm L}}{{\rm d}\ln R_{\rm L}}\right)\right|_{\delta_{\rm b}^{\rm L}=0}=-\frac{1}{\delta_{\rm v}^{\rm L}}
\frac{{\rm d}\ln (\nu_{\rm v} \bar{\mathcal{P}}_{\rm v})}{{\rm d}\ln\nu_{\rm v}}=-\frac{1}{\delta_{\rm v}^{\rm L}}\left[1+\frac{{\rm d}\ln\bar{\mathcal P}_{\rm v}}{{\rm d}\ln\nu_{\rm v}}\right].
\end{equation}
The Eulerian linear bias is related to the Lagrangian one through
$b_{\rm v}=1+b_{\rm v}^{\rm L}$, yielding
\begin{equation}\label{eq|bias}
b_{\rm v}(\nu_{\rm v})=1-\frac{1}{\delta_{\rm v}^{\rm L}}\left[1+\frac{{\rm d}\ln\bar{\mathcal P}_{\rm v}}{{\rm d}\ln\nu_{\rm v}}\right]\; .
\end{equation}
This expression has the same formal structure as its halo counterpart, but the negative sign of $\delta_{\rm v}^{\rm L}$ leads
to a qualitatively different dependence of the bias on the characteristic void size.

For the stationary solution derived in
Section \ref{sec|stationary}, we have explicitly
\begin{equation}\label{eq|bias_nonlinear}
\begin{aligned}
b_{\rm v}(\nu_{\rm v})= 1+\frac{1}{\delta_{\rm v}^{\rm L}} & \Bigg[-1
-\frac{2}{1+\lambda}\frac{{\rm d}}{{\rm d}\ln\nu_{\rm v}}\ln\left(\frac{B_{\rm v}}{\nu_{\rm v}}\right)+\\
&\\
&+ \frac{2}{1+\lambda}\frac{{\mathcal A}^{1-\lambda}\,
\nu_{\rm v}^{2}\,\left(\cfrac{B_{\rm v}}{\nu_{\rm v}}\right)^{4/(1+\lambda)}}{1+
\displaystyle \frac{2(1-\lambda)}{1+\lambda}{\mathcal A}^{1-\lambda}\int_0^{\nu_{\rm v}}
{\rm d}\nu_{\rm v}'\, \nu_{\rm v}' \left(\frac{B_{\rm v}}{\nu_{\rm v}'} \right)^{4/(1+\lambda)}}\Bigg]\; .
\end{aligned}
\end{equation}
For $\lambda<1$ and $B_{\rm v}/\nu_{\rm v}\rightarrow1$, the high-$\nu_{\rm v}$
tail yields the finite limit
\begin{equation}\label{eq|bias_asymptote}
b_{\rm v}(\nu_{\rm v}\rightarrow \infty)
\approx 1+\frac{1+\lambda}{(1-\lambda)\delta_{\rm v}^{\rm L}}
=1-\frac{1+\lambda}{(1-\lambda)|\delta_{\rm v}^{\rm L}|}~.
\end{equation}
When $B_{\rm v}(\nu_{\rm v})=\nu_{\rm v}$ the full expression simplifies to 
\begin{equation}\label{eq|bias_easy}
b_{\rm v}(\nu_{\rm v})\approx 1+\frac{1}{\delta_{\rm v}^{\rm L}}\,\left[-1+\frac{2}{1+\lambda}\, \cfrac{{\mathcal A}^{1-\lambda}\, \nu_{\rm v}^2}{1+\cfrac{1-\lambda}{1+\lambda}\, {\mathcal A}^{1-\lambda}\, \nu_{\rm v}^2}\right] ~,
\end{equation}
from which it is easily seen that as $\lambda\rightarrow 1$ the standard Press \& Schechter bias $b_{\rm v}\approx 1+(-1+\nu_{\rm v}^2)/\delta_{\rm v}^{\rm L}$ is recovered.

\subsection{Outer void profile}\label{sec|Void_profile}

Finally, we can exploit the stochastic formalism to predict the outer matter density profile around voids. On sufficiently large scales, 
the Eulerian void-matter cross-correlation directly
measures the mean matter density contrast around void centers, 
thus exploiting the linear bias approximation we can write 
\begin{equation}
\delta_{\rm m}(r|R)\approx
\xi_{\rm vm}(r|R)
\approx
b_{\rm v}(R)\,\xi_{\rm mm}(r)~.
\end{equation}
where $b_{\rm v}(R)$ is the linear Eulerian void bias derived above and
\begin{equation}
\xi_{\rm mm}(r)=
\int_0^\infty\frac{k^2\,{\rm d}k}{2\pi^2}\,
P(k)\,\frac{\sin kr}{kr}
\end{equation}
is the linear matter correlation function. 
This relation is expected to measure the outer void density profile on large scales, and is not intended to describe the void interior or the compensation region.
For an equal-weight stack of individual void profiles in a radius bin $R\in[R_{\rm min},R_{\rm max}]$, averaging over the void population gives
\begin{equation}\label{eq|profile_average}
\langle\delta_{\rm m}\rangle(x) = \frac{\displaystyle\int_{R_{\rm min}}^{R_{\rm max}}{\rm d}\ln R\, \cfrac{{\rm d}n_{\rm v}}{{\rm d}\ln R}\, b_{\rm v}(R)\, \xi_{\rm mm}(x R)}{\displaystyle\int_{R_{\rm min}}^{R_{\rm max}}{\rm d}\ln R\, \cfrac{{\rm d}n_{\rm v}}{{\rm d}\ln R}}
\end{equation}
with $x\equiv r/R$.

\section{Numerical simulations and statistical analysis}
\label{sec|numerics}

In this Section we describe the numerical simulations and void catalogs used throughout our analysis, together with the procedures adopted to measure the VSF, large-scale bias, and outer density profiles. We then introduce the Bayesian framework exploited to confront these measurements with the prediction of the stochastic theory and constrain the related parameters.

\subsection{Simulated void catalog}\label{sec|sims}

We test the stochastic framework using an ensemble of ten independent simulations generated with the \texttt{PyCOLA} code \cite{Tassev2013,Tassev2015,Tassev2015code}. \texttt{PyCOLA} combines
second-order Lagrangian perturbation theory for the large-scale displacement
field with a particle-mesh $N$-body treatment of the residual nonlinear
evolution. This makes it particularly well suited to the present application,
as it allows us to sample a large total volume through several independent
simulations at reasonable computational cost, while retaining the nonlinear
cosmic-web dynamics relevant to void abundance and clustering.

Each simulation contains $N_{\rm p}^3$ equal-mass particles with
$N_{\rm p}=512$ in a periodic cube of side
$L_{\rm box}=1000\,h^{-1}{\rm Mpc}$, corresponding to a volume
$V_{\rm box}=L_{\rm box}^3=1\,(h^{-1}{\rm Gpc})^3$ and to a mean
inter-particle separation
$\ell_{\rm p}=L_{\rm box}/N_{\rm p}\approx2\,h^{-1}{\rm Mpc}$.
Initial conditions at $z_{\rm ini}=30$ are generated from a matter
power spectrum computed with \texttt{CAMB}
\cite{Lewis2000,Lewis2011code,Lewis2026} and evolved in linear theory. All
remaining numerical settings are kept at their 
values from the standard \texttt{PyCOLA} distribution.

At each output time, for the purpose of the present analysis, particle masses
are deposited on a $512^3$ Cartesian mesh using a cloud-in-cell assignment,
from which we construct the matter density contrast field
$\delta_{\rm m}({\bf x})\equiv\rho({\bf x})/\bar\rho-1$. The momentum field is
deposited on the same mesh and divided by the density to obtain the
mass-weighted peculiar velocity field $\mathbf{v}(\mathbf{x})$. Its divergence is evaluated in Fourier
space and expressed in the dimensionless form $\nabla_{\mathbf{x}}\cdot{\bf v}/aH$, where $a$ is the scale factor (normalized to unity at the present time) and $H$ is the Hubble rate.

Our primary void catalogs are constructed with the spherical underdensity
finder implemented in \texttt{Pylians}
\cite{Villa2018code,villa2024code}, following the method of
\cite{Banerjee2016}. The algorithm operates on the gridded matter density
field, identifies candidate underdense centers, and assigns to each accepted object a radius $R$ such that the mean enclosed
matter density contrast
\begin{equation}
\Delta(<R)\equiv
\frac{3}{R^3}\int_0^R {\rm d}r\,r^2\,\delta_{\rm m}(r)
=\delta_{\rm v}
\end{equation}
matches the nonlinear void-selection threshold $\delta_{\rm v}$. The search is performed over
a densely sampled array of candidate radii, while duplicate or overlapping
detections are removed according to the hierarchy implemented by the finder.
We repeat the procedure for the six nonlinear thresholds listed in
Table~\ref{tab|thresholds} and spanning the range $\delta_{\rm v}\in [-0.8,-0.3]$. Their linearly extrapolated counterparts are
obtained from the spherical-evolution mapping by inverting
Equation~(\ref{eq|R_L}). Since the finder operates on a gridded density field,
the smallest recovered spheres may be affected by finite particle and mesh
resolution. After convergence testing we conservatively retain only voids with radii larger than a
scale $R_{\rm res}\approx 3\, \ell_{\rm p}$ equal to three times the mean interparticle separation.

\begin{table}[t]
\centering
\caption{Nonlinear enclosed-density thresholds used to construct the
spherical void catalogs, the corresponding linearly extrapolated thresholds and ratios of Eulerian to Lagrangian radii.}
\label{tab|thresholds}
\newcolumntype{C}{>{\centering\arraybackslash}X}
\begin{tabularx}{\textwidth}{CCC}
\toprule
$\delta_{\rm v}$ & $\delta_{\rm v}^{\rm L}$ & $R/R_{\rm L}$ \\
\midrule
$-0.3$ & $-0.40$ & $1.13$ \\
$-0.4$ & $-0.60$ & $1.19$ \\
$-0.5$ & $-0.87$ & $1.26$ \\
$-0.6$ & $-1.24$ & $1.36$ \\
$-0.7$ & $-1.80$ & $1.49$ \\
$-0.8$ & $-2.78$ & $1.71$ \\
\bottomrule
\end{tabularx}
\end{table}

Void radii are binned in logarithmic intervals
$\Delta\ln R_i$. Denoting by $N_i$ the number of objects in the $i$-th bin,
the VSF is estimated as
\begin{equation}
\left.\frac{{\rm d}n_{\rm v}}{{\rm d}\ln R}\right|_i
=
\frac{N_i}{V_{\rm box}\,\Delta\ln R_i}~.
\end{equation}
A complementary analysis based on watershed-defined voids, used to assess the robustness of our VSF against the void-identification procedure, is described in Appendix~\ref{app|watershed}.

The large-scale void bias is measured from the cross-correlation between void
centers and the matter density field. For a given radius selection $R$, we
construct the void-center number-density contrast
$\delta_{n_{\rm v}}(\mathbf{x}|R)
=n_{\rm v}(\mathbf{x}|R)/\bar n_{\rm v}(R)-1$
and Fourier transform it together with the matter density contrast
$\delta_{\rm m}(\mathbf{x})=\rho(\mathbf{x})/\bar\rho-1$.
We then estimate the void--matter cross-spectrum and matter auto-spectrum as
\begin{equation}
P_{\rm vm}(k|R)=
\left\langle
{\rm Re}\left[
\delta_{n_{\rm v}}(\mathbf{k}|R)\,
\delta_{\rm m}^{*}(\mathbf{k})
\right]\right\rangle_k,
\qquad
P_{\rm mm}(k)=
\left\langle
|\delta_{\rm m}(\mathbf{k})|^2
\right\rangle_k ,
\end{equation}
where $\langle\cdots\rangle_k$ denotes an average over Fourier modes within a
spherical shell centered at wavenumber $k$. The scale-dependent void bias is
then estimated as
\begin{equation}
b_{\rm v}(k|R)=\frac{P_{\rm vm}(k|R)}{P_{\rm mm}(k)}~.
\end{equation}
This estimator avoids the leading Poisson shot-noise subtraction required by
the corresponding void auto-spectrum and is less sensitive to void exclusion.
The linear bias is obtained by fitting a constant to the low-$k$ plateau.

Finally, we measure the mean matter density profile $\delta_{\rm m}(r|R)$ by stacking
spherical shells around the void centers and expressing the separation through
the rescaled variable $x\equiv r/R$. We focus on voids with radii
$R\in[10,25]\,h^{-1}{\rm Mpc}$ and on the radial interval $x\in[3,8]$, where
the large-scale linear-bias approximation underlying the theoretical prediction
is expected to be reliable.

\subsection{Bayesian analysis}
\label{sec|inference}

To fit the simulated VSFs with our stochastic solution we adopt a fully
Bayesian framework characterized by the parameter set
$\theta\equiv\{\beta_{\rm v},\gamma_{\rm v},\lambda\}$, including the
noise-modulation parameters $(\beta_{\rm v},\gamma_{\rm v})$ entering
$B_{\rm v}(\nu_{\rm v})$ and the parameter $\lambda$ describing population-dependent diffusion. We implement a Gaussian log-likelihood
\begin{equation}\label{eq|likelihood}
\ln \mathcal{L}(\theta)=-\frac{1}{2}\,\chi^2(\theta)= -\frac{1}{2}\,\sum_i
\frac{\left[\mathcal{M}(R_i|\theta)-\mathcal{D}(R_i)\right]^2}
{\sigma_{\mathcal D,i}^2}~.
\end{equation}
Here for each bin in void radius $\mathcal{M}(R_i|\theta)=
\log[{\rm d}n_{\rm v}/{\rm d}\ln R](R_i|\theta)$
is the model prediction and
\begin{equation}
\mathcal{D}(R_i)=
\log\left[
\frac{\sum_{r=1}^{N_{\rm sim}}N_i^{(r)}}
{N_{\rm sim}V_{\rm box}\Delta\ln R_i}
\right]~
\end{equation}
is the simulated data. The latter correspond to the VSF obtained by combining the counts $N_i^{(r)}$ from
$N_{\rm sim}=10$ of our independent simulations (see Section \ref{sec|sims}) in that radius bin, and dividing by the total volume $N_{\rm sim}V_{\rm box}\approx 10\,(h^{-1}\,\mathrm{Gpc})^3$. The uncertainty $\sigma_{\mathcal D,i}$ is estimated independently for each radius bin from the inter-realization scatter of the linear VSF and
propagated to the logarithm of the mean abundance. 

We adopt flat priors $\pi(\theta)$ on the parameters
$\beta_{\rm v}\in[0,1]$, $\lambda\in[0,2]$, and
$\gamma_{\rm v}\in[0,(1+\lambda)/4]$. We sample the posterior
$\mathcal{P}(\theta)\propto\mathcal{L}(\theta)\pi(\theta)$ using the AI-enhanced importance nested-sampling algorithm implemented in the Python package
\texttt{Nautilus} \cite{Lange2024}, with $1000$ live points and $4$ neural
networks for determining the live-set boundaries. Posterior analysis and visualization are
performed via the \texttt{getDist} package \cite{Lewis2025}.

\section{Results}\label{sec|results}

Here we present the outcomes of our analysis, and the related physical interpretation.

\begin{figure}[t!]
    \centering  \includegraphics[width=0.9\textwidth]{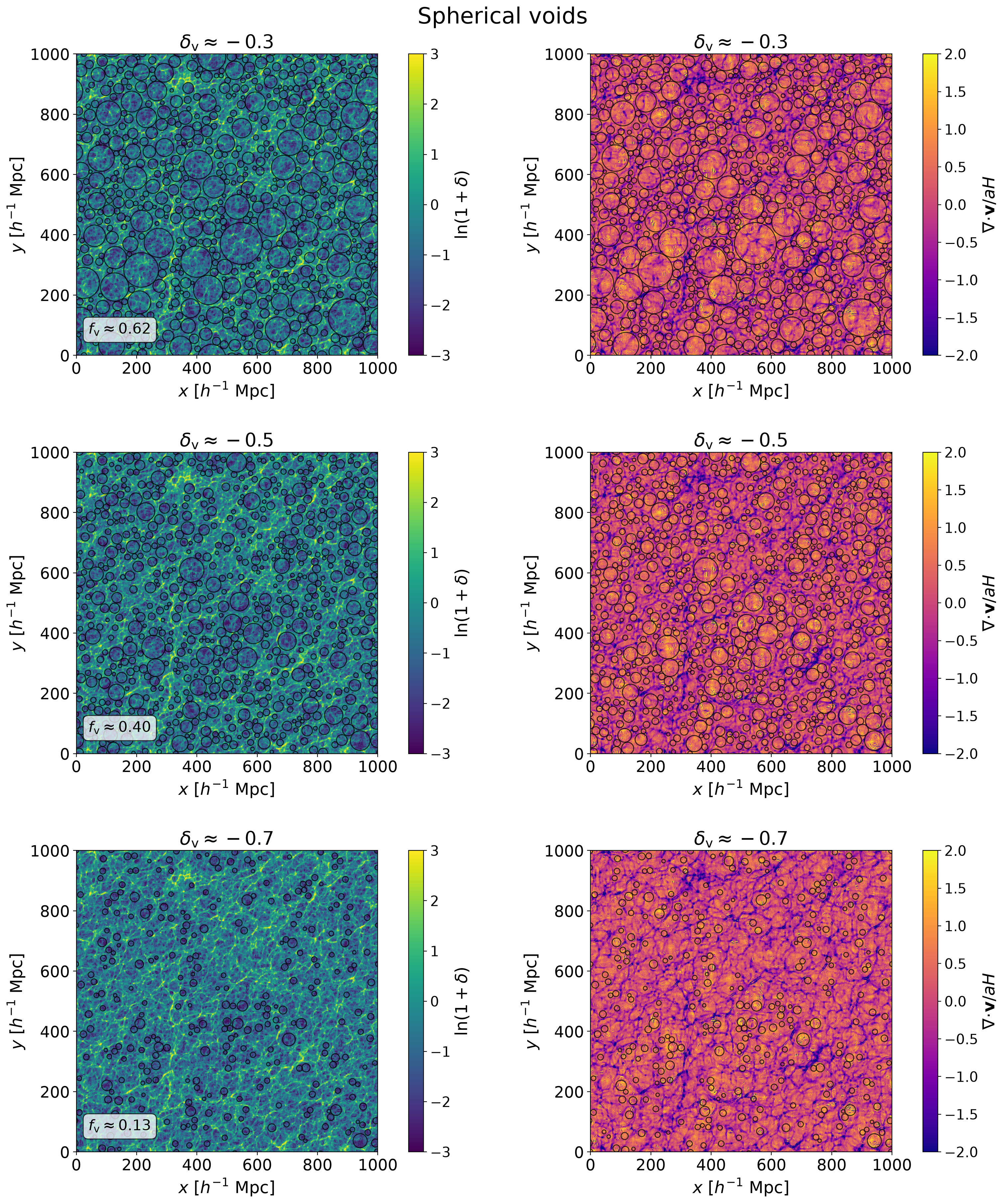}\\
    \caption{Slices through the density and velocity fields at $z\approx 0$ in one of our \texttt{PyCOLA} simulations on a periodic box of $1\,(h^{-1}\,\mathrm{Gpc})^3$ volume. The colorscale on the left column shows the logarithmic density field $\ln(1+\delta)$, while on the right column shows the normalized velocity divergence $\nabla\cdot{\bf v}/aH$. Black circles mark the intersections with the displayed plane of the spherical underdensity voids identified with the \texttt{Pylians} finder. From top to bottom, the rows correspond to nonlinear density thresholds $\delta_{\rm v}\approx-0.3$, $-0.5$, and $-0.7$. The labels in the left panels report the summed spherical volume fraction, $f_{\rm v}\equiv V_{\rm box}^{-1}\sum_i 4\pi R_i^3/3$ for the corresponding void population with radii $R_i$.}
    \label{fig|voids_spherical}
\end{figure}

\subsection{Void size function}

Figure~\ref{fig|voids_spherical} shows in color-code representative slices of the matter density and velocity divergence field at $z\approx 0$. In each panel circles illustrate the projected size of voids identified with the spherical underdensity algorithm discussed in Section \ref{sec|numerics} at a given selection threshold $\delta_{\rm v}$. Specifically, when a spherical void with radius $R$ intersects the displayed plane at periodic distance $\Delta z$ from its center, the plotted circle has radius $R_\perp=(R^2-\Delta z^2)^{1/2}$; periodic copies are included for objects crossing a box boundary. The quantity quoted in the left panels is the
spherical volume fraction $f_{\rm v}\equiv \sum_i 4\pi\,R_{i}^3/3 V_{\rm box}$ summed over the void population.

The different rows in Figure~\ref{fig|voids_spherical} provide a visual overview of how the selected void population changes with the nonlinear density threshold.  At $\delta_{\rm v}\approx-0.3$ the catalog contains a dense network of spheres sampling broad underdense environments and has a summed spherical volume fraction $f_{\rm v}\approx 0.62$. Tightening the selection to
$\delta_{\rm v}\approx -0.5$ and $-0.7$ progressively isolates fewer and deeper regions, reducing the corresponding volume fractions to approximately $f_{\rm v}\approx 0.40$ and $0.13$. It is quite evident that circles follow the low-density domains in the left column and are preferentially associated with expanding regions of positive velocity divergence in
the right column.
The visual progression also clarifies how the catalog composition changes for different $\delta_{\rm v}$. Shallow catalogs include extended, mutually interacting environments and can therefore retain a stronger imprint of merging, exclusion, and  competition for volume.  Deep catalogs select a much rarer subset centered on the most evacuated
regions, for which spherical evolution is expected to provide a better description.

\begin{figure}[t!]
\centering\includegraphics[width=0.9\textwidth]{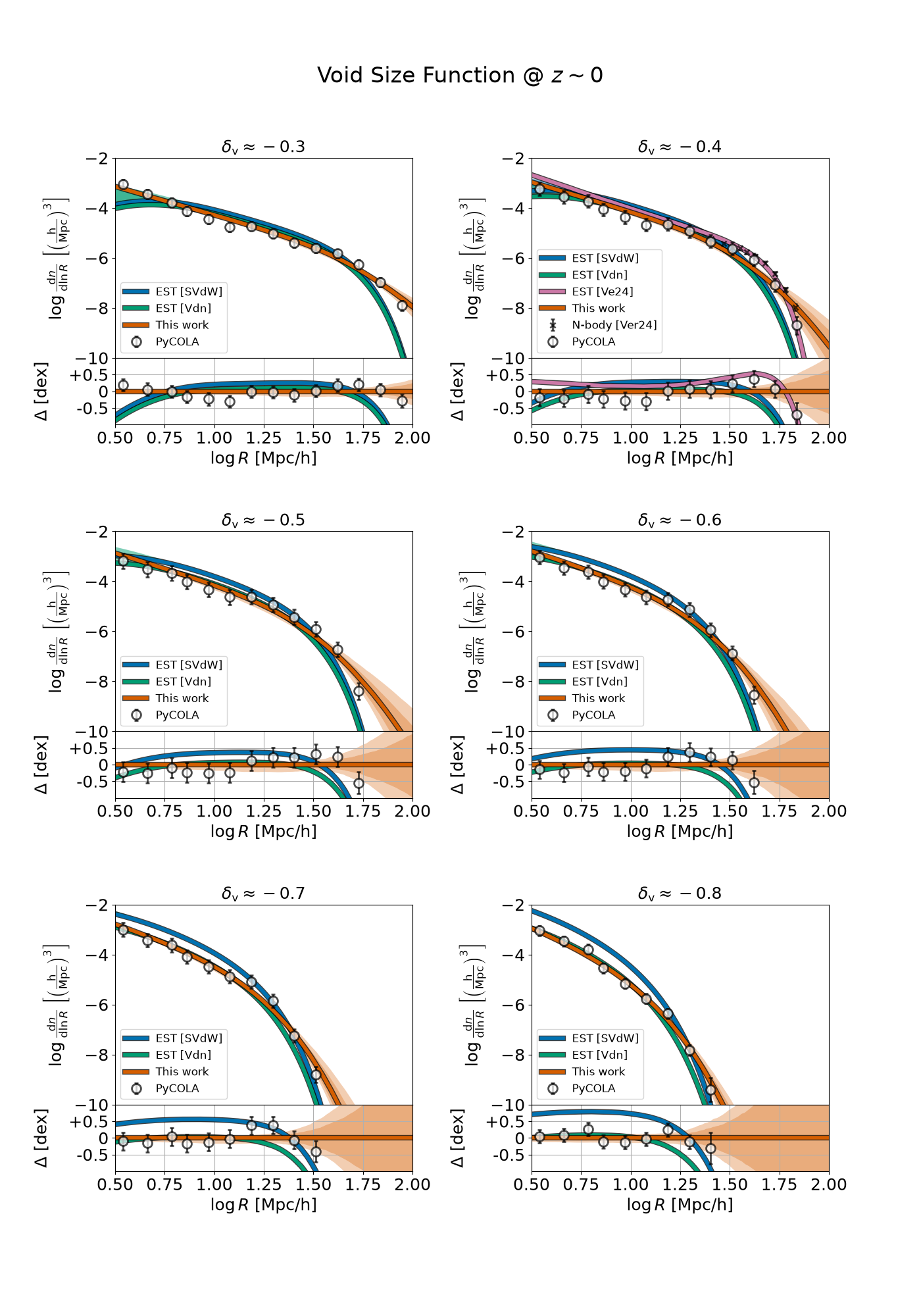}\\
    \caption{Void size function (VSF) at $z\approx 0$ for nonlinear density thresholds $\delta_{\rm v}\approx -0.3$, $-0.4$, $-0.5$, $-0.6$, $-0.7$, and $-0.8$ (from top left to bottom right). Open circles show the VSF measured by combining $10$ independent \texttt{PyCOLA} realizations, corresponding to a total simulated volume of $10\,(h^{-1}\,{\rm Gpc})^3$; error bars are estimated from the inter-realization scatter. The orange curves show the posterior-median prediction of our stochastic model, with the shaded regions indicating the $68\%$  and $95\%$ credible intervals. For comparison, blue and green curves show the standard excursion set predictions mapped to Eulerian space with the SVdW and Vdn prescriptions, with the associated shaded regions bracketing the dependence on the second barrier threshold $\delta_{\rm c}^{\rm L}\in [1.06,1.686]$. For the $\delta_{\rm v}\approx-0.4$ case we additionally show the effective moving-barrier excursion set prediction of \cite{Verza2024}, adopting the original number-conserving Lagrangian-to-Eulerian mapping used in that work (magenta curve), together with the corresponding DEMNUni measurements (crosses). The lower sub-panels show the logarithmic residuals with respect to the best-fit from this work.}
    \label{fig|VSF_z0}
\end{figure}

Figure \ref{fig|VSF_z0} illustrates as circles with error bars in various panels the VSF at different void selection thresholds constructed from the simulations. The fits to the simulated data with the stochastic framework are displayed as orange curves surrounded by shaded areas, indicating the median and the 68\%-95\% credible intervals. For comparison, we also plot the standard two-barrier excursion set VSF summarized in Appendix~\ref{app|EST} and mapped to Eulerian space with both the SVdW (blue) and Vdn (green) prescriptions. The positive barrier is varied between the turnaround and spherical-collapse values, $\delta_{\rm c}^{\rm L}=1.06$ and $1.686$, and the resulting envelope is shown as a theoretical band (blue and green shaded areas, barely visible at low radii for the shallower thresholds). The lower sub-panels show the logarithmic residuals with respect to the best-fit from our stochastic framework.
Overall, the stochastic model provides an adequate description of the simulated data over the full fitted radius interval and for all the void selection thresholds. This is particularly clear in the residual panels, where the simulation measurements fluctuate around zero without a coherent trend. 

The standard excursion set prescriptions reproduce reasonably well the abundance of the deepest, shell-crossing-like voids over the resolved range, but toward progressively shallower thresholds their large-radius decline becomes increasingly steeper than that measured in the simulations. More elaborate excursion set models, incorporating correlated trajectories and an effective moving barrier (see Appendix~\ref{app|EST}), can however perform substantially better at shallower thresholds. To illustrate this point, in the $\delta_{\rm v}\approx-0.4$ panel we additionally show the prediction of \cite{Verza2024}, together with the corresponding DEMNUni measurements from the same simulation suite used to calibrate their Lagrangian effective-barrier model. This construction provides a substantially more flexible excursion set description and reproduces the numerical abundance well at intermediate and large radii, illustrating that additional freedom within excursion set theory can account for a significant part of the threshold-dependent phenomenology.

We stress that all excursion set curves shown in Figure~\ref{fig|VSF_z0} are included primarily as reference benchmarks and should not be interpreted as models being compared with our stochastic framework on an equal statistical footing. The standard SVdW and Vdn predictions are essentially fixed once the physical void threshold is specified, whereas the effective-barrier model of \cite{Verza2024} introduces additional freedom calibrated on a different simulation set; by contrast, the stochastic parameters are inferred directly from each measured VSF considered here. We therefore do not use the relative agreement of these curves with the data to claim a statistical preference for the stochastic framework, nor do we perform any formal model-selection exercise among these different descriptions.

The distinction we emphasize is instead conceptual. In the effective-barrier excursion set approach, the additional freedom is encoded through a calibrated, threshold-dependent moving barrier, whereas in our framework the physical void threshold is kept fixed and departures from the simplest abundance are encoded in the state- and population-dependent stochastic diffusion. Within the latter description, the increasingly extended large-radius tail toward shallower selections is associated with $\lambda<1$, for which the stationary VSF develops a power-law asymptotic behavior, in contrast to the Gaussian-like cutoff characteristic of the simplest constant-barrier excursion set models.

\begin{figure}[t!]
    \centering
\includegraphics[width=0.55\textwidth]{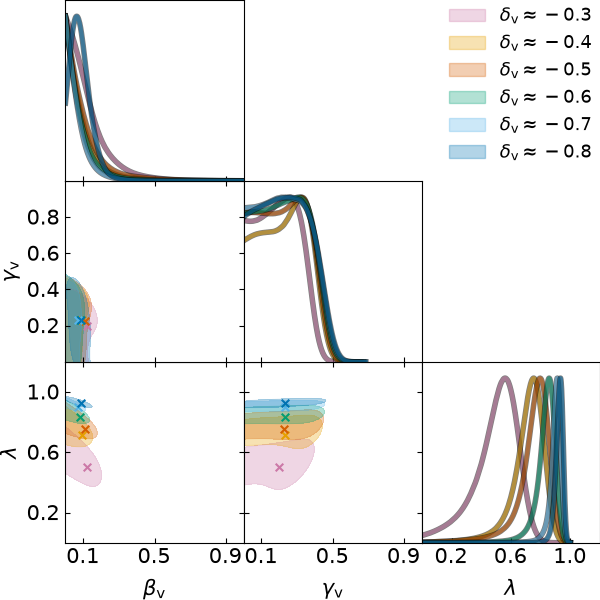}\\
    \caption{Joint and marginalized posterior distributions of the stochastic parameters $(\beta_{\rm v},\gamma_{\rm v},\lambda)$ inferred from fitting the local VSF. These parameters enter the effective diffusion coefficient as $\mathcal{D}_{\rm eff}\propto \left(\nu_{\rm v}/B_{\rm v}\right)^2 \mathcal{P}_{\rm v}^{\,\lambda-1} = (1+\beta_{\rm v}/\nu_{\rm v}^{2\gamma_{\rm v}})^{-2} \,\mathcal{P}_{\rm v}^{\,\lambda-1}$, with $(\beta_{\rm v},\gamma_{\rm v})$ controlling the state-dependent modulation of the stochastic forcing and $\lambda$ its nonlinear dependence on the occupation of void-size state space. Colors correspond to $\delta_{\rm v}\approx -0.3$ (magenta), $-0.4$ (yellow), $-0.5$ (orange), $-0.6$ (green), $-0.7$ (cyan), and $-0.8$ (blue). The one-dimensional marginalized distributions are normalized to unit peak, and crosses mark the best-fitting parameter values.}
    \label{fig|VSN_params}
\end{figure}

Note that for the deepest selections $\delta_{\rm v}\lesssim-0.6$, the upper credible region broadens appreciably toward the largest radii. This reflects the concentration of the posterior close to $\lambda=1$, predominantly on its $\lambda<1$ side. While $\lambda=1$ yields a Gaussian high-$\nu_{\rm v}$ cutoff, even slightly smaller values eventually generate an algebraic tail. Such solutions can remain nearly degenerate over the well-sampled radius range but diverge rapidly in the sparsely populated high-$\nu_{\rm v}$ tail. Conversely, $\lambda>1$ produces a finite-support cutoff and is strongly penalized by the simulated data.

Figure~\ref{fig|VSN_params} displays the joint posterior distributions for the parameters of the stochastic framework. The parameters $\beta_{\rm v}$ and $\gamma_{\rm v}$ of the noise modulation are individually covariant and only weakly constrained for several thresholds. In most cases the posterior of $\beta_{\rm v}$ is concentrated near the lower prior boundary or yields only an upper limit, indicating that the noise modulation $B_{\rm v}/\nu_{\rm v}=1+\beta_{\rm v}/\nu_{\rm v}^{2\gamma_{\rm v}}$ is mild. On the other hand, the parameter $\lambda$ controlling population-dependent diffusion exhibits a peaked posterior and shows a clear dependence on the void-selection threshold: deep void populations approach the linear Fokker--Planck value $\lambda=1$, whereas shallower catalogs favor progressively smaller values. Although the adopted prior extends to $\lambda>1$, the posterior shows negligible support in this regime. This can be understood from the qualitative behavior of the stationary solution: for $\lambda>1$ the effective diffusion is suppressed in weakly occupied regions of state space and the VSF develops a large-radius cutoff that is too sharp to reproduce the simulated data.

\begin{figure}[t!]
    \centering
    \includegraphics[width=0.9\textwidth]{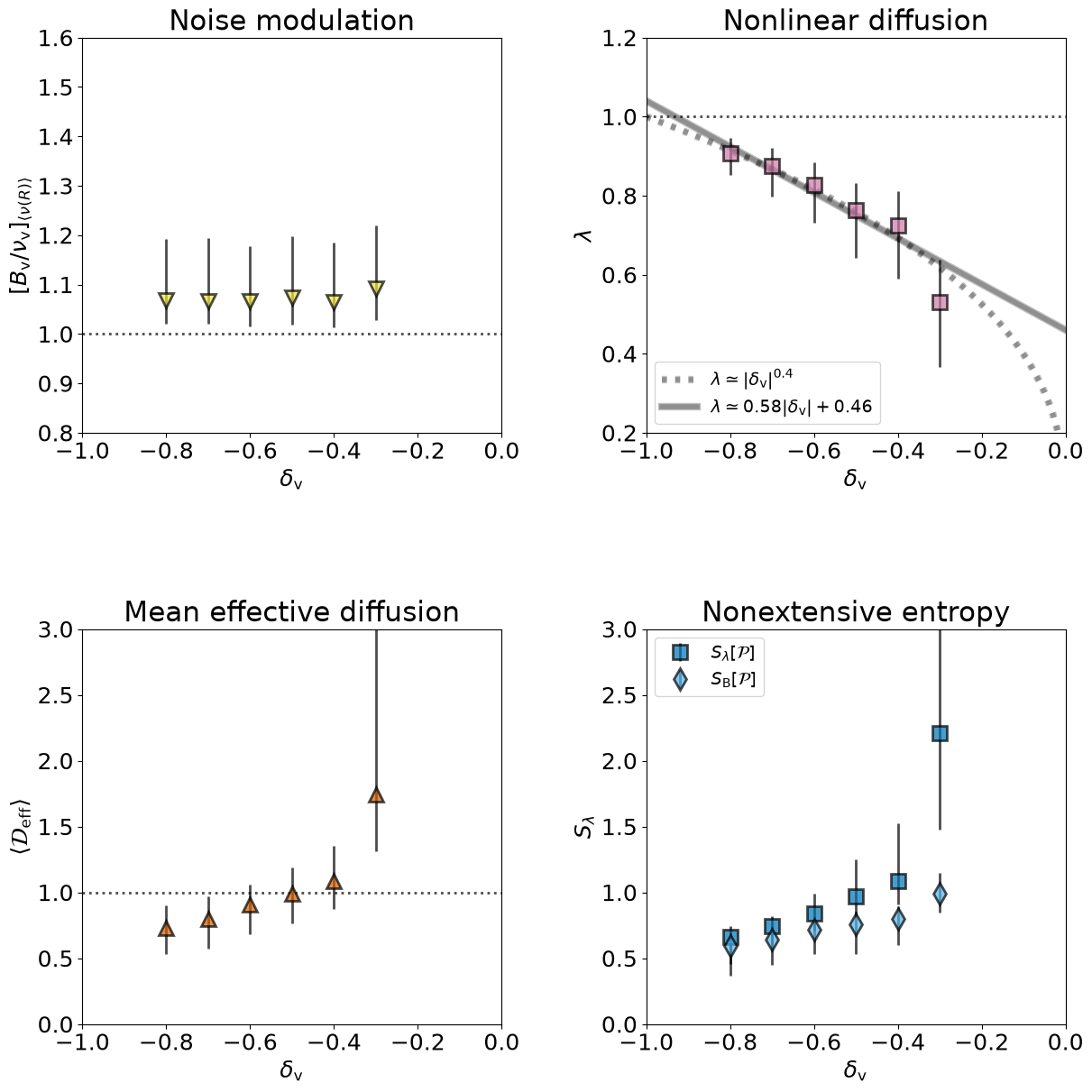}\\
    \caption{Properties of the stochastic void dynamics at $z\approx 0$ as a function of the nonlinear void selection threshold $\delta_{\rm v}$, as reconstructed from the posterior fits to the local VSF. \emph{Top left:} state-dependent noise modulation, $B_{\rm v}/\nu_{\rm v} =1+\beta_{\rm v}/\nu_{\rm v}^{2\gamma_{\rm v}}$, evaluated at the mean value of $\nu_{\rm v}(R)$ over the radius interval sampled by each void population. \emph{Top right:} nonlinear-diffusion parameter $\lambda$; solid and dotted grey curves illustrate, respectively, linear and power-law descriptions of its dependence on $\delta_{\rm v}$, while the horizontal dotted line marks the linear Fokker-Planck limit $\lambda=1$. \emph{Bottom left:} population-averaged effective diffusion coefficient, $\langle D_{\rm eff}\rangle = \int d\nu_{\rm v}\, \left(\nu_{\rm v}/B_{\rm v}\right)^2 \,\bar{\cal P}_{\rm v}^{\,\lambda}$; the dotted line illustrates the reference value $\langle \mathcal{D}_{\rm eff}\rangle=1$ applying for $B_{\rm v}=\nu_{\rm v}$ and $\lambda=1$. \emph{Bottom right:} squares show the Tsallis non-extensive entropy $S_\lambda=[\int d\nu_{\rm v}\,\bar{\cal P}_{\rm v}^{\,\lambda}-1]/(1-\lambda)$ (squares) and diamonds show the Boltzmann-Gibbs entropy $S_{\rm B}=-\int d\nu_{\rm v}\,\bar{\cal P}_{\rm v}\ln\bar{\cal P}_{\rm v}$ evaluated for the same best-fit stationary distribution.}
    \label{fig|voids_noise}
\end{figure}

Figure~\ref{fig|voids_noise} highlights more clearly the dependence on the selection threshold and translates the raw parameters into quantities with a more direct physical interpretation. The state-dependent noise modulation $B_{\rm v}/\nu_{\rm v}$ remains mild at the representative $\nu_{\rm v}$ of each threshold-selected sample. By contrast, $\lambda$ varies appreciably, indicating that the main change in the stationary VSF is associated with the probability-dependent component of the diffusion. Linear and power-law fits to the trend $\lambda(\delta_{\rm v})$ are also shown, although the overlap among the corresponding marginalized posteriors cautions against interpreting either relation as a robust calibration. 

The population-averaged effective diffusion coefficient $\mathcal{D}_{\rm eff}=(\nu_{\rm v}/B_{\rm v})^2\,
\bar{\mathcal P}_{\rm v}^{\lambda-1}$ defined in
Equation~(\ref{eq|Deff}) is smaller than or comparable to the linear
reference value for the deepest samples and rises above unity toward
shallower selections. This behavior reflects the competition between the
state-dependent suppression factor $(\nu_{\rm v}/B_{\rm v})^2$ and the
population-dependent factor $\bar{\mathcal P}_{\rm v}^{\lambda-1}$.
Correspondingly, the entropy
$S_\lambda\equiv (\int {\rm d}\nu_{\rm v}\,\bar{\mathcal P}_{\rm v}^{\lambda}-1)/(1-\lambda)$, defined in Equation~(\ref{eq|entropy}), increasingly departs from the Boltzmann--Gibbs value toward shallower $\delta_{\rm v}$. The large uncertainties at the shallowest threshold do not imply that the VSF itself is poorly constrained; rather, these derived integral quantities become intrinsically sensitive to the sparsely sampled algebraic tail as the posterior of $\lambda$ approaches the convergence boundary
$\lambda=1/3$. In the limit $B_{\rm v}\approx\nu_{\rm v}$, the two diagnostics are exactly related by $\langle\mathcal D_{\rm eff}\rangle =1+(1-\lambda)S_\lambda$,
while the inferred $B_{\rm v}/\nu_{\rm v}\approx1$ introduces only a modest
correction in the full model. The two diagnostics therefore consistently
associate the shallower void populations with stronger departures from
extensive, linear diffusion, in accordance with the decreasing values of
$\lambda$ inferred from the VSF.

\begin{figure}[t!]
    \centering
    \includegraphics[width=\textwidth]{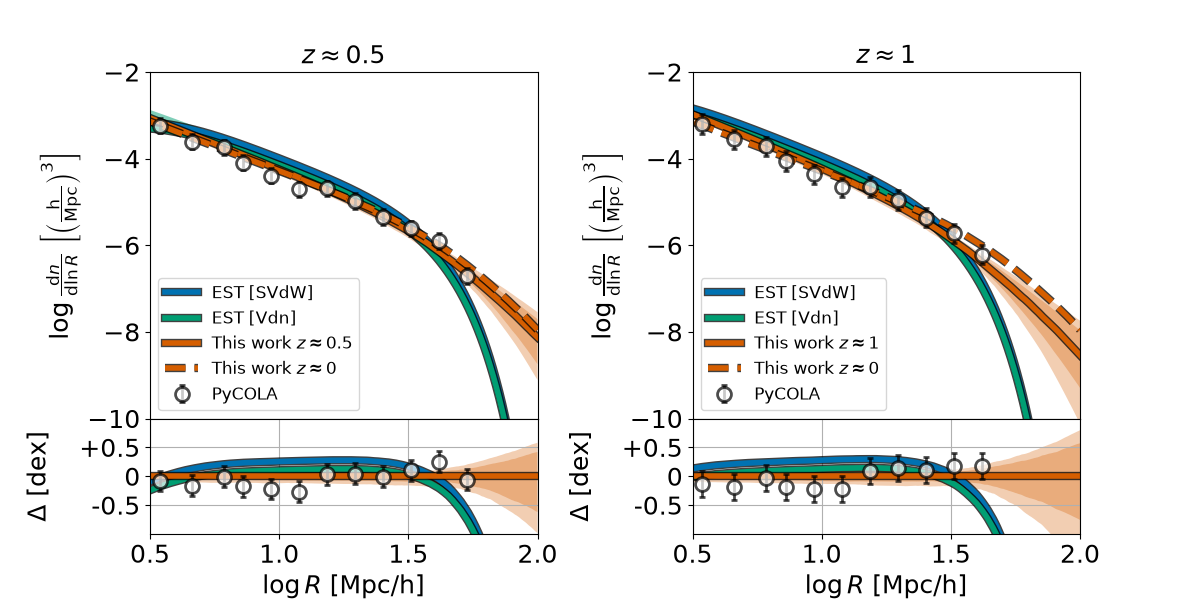}\\
    \vspace{2cm}
    \includegraphics[width=0.5\textwidth]{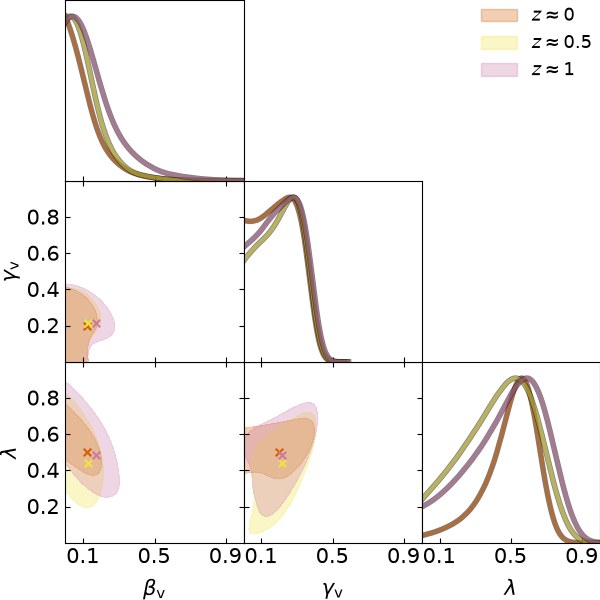}\\
    \caption{Redshift evolution of the VSF at fixed nonlinear density threshold $\delta_{\rm v}\approx -0.3$. \textit{Top panels:} circles illustrate VSF measurements at $z\approx 0.5$ (left) and $z\approx 1$ (right) from our \texttt{PyCOLA} simulations (circles), while the orange solid line with shaded areas show the posterior median and the $68\%$ and $95\%$ credible intervals. For reference, the dashed orange curve shows the $z\approx 0$ best-fit. For comparison, solid blue and green curves show the standard excursion set predictions
    mapped to Eulerian space with the SVdW and Vdn prescriptions, and the associated shaded regions bracket the dependence on the second barrier threshold $\delta_c^{\rm L}\in [1.06, 1.686]$. The sub-panels show the logarithmic residuals with respect to the best-fit at the given redshift from this work. \textit{Bottom panel}: joint and marginalized posterior distributions of $(\beta_{\rm v},\gamma_{\rm v},\lambda)$ at $z\approx 0$ (red), $z\approx 0.5$ (yellow), and $z\approx 1$ (magenta); the one-dimensional marginalized distributions are normalized to unit peak, and crosses mark the best-fitting parameter values.}
    \label{fig|voids_zevo}
\end{figure}

Figure~\ref{fig|voids_zevo} tests the redshift evolution of the shallow
$\delta_{\rm v}\approx-0.3$ population. The VSF changes visibly between
$z\approx0$, $0.5$, and $1$: at earlier times the abundance of the largest
voids is reduced, as expected from the smaller linear growth factor and the
less advanced development of extended underdense regions. Separate stochastic
fits at $z\approx0.5$ and $1$ continue to reproduce the measured VSF over the
fitted interval. The corresponding joint posterior distributions overlap
substantially, providing no statistically compelling evidence for evolution
of the stochastic parameters over the redshift range explored.

Within the precision of the present simulations, most of the VSF evolution can therefore be accommodated by the explicit growth-factor dependence encoded in $\nu_{\rm v}$, while the stochastic parameters remain compatible across
epochs. This provides empirical support for the stationary approximation over
the redshift interval explored here. We stress, however, that this does not
constitute a direct measurement of the relaxation timescale of the stochastic
process, nor does it establish that a stationary regime has been fully reached
by $z\approx1$. A joint analysis of matched snapshots, together with a larger
simulation ensemble, will be required for a more stringent test of the
stationary approximation.

\begin{figure}[t!]
    \centering \includegraphics[width=0.85\textwidth]{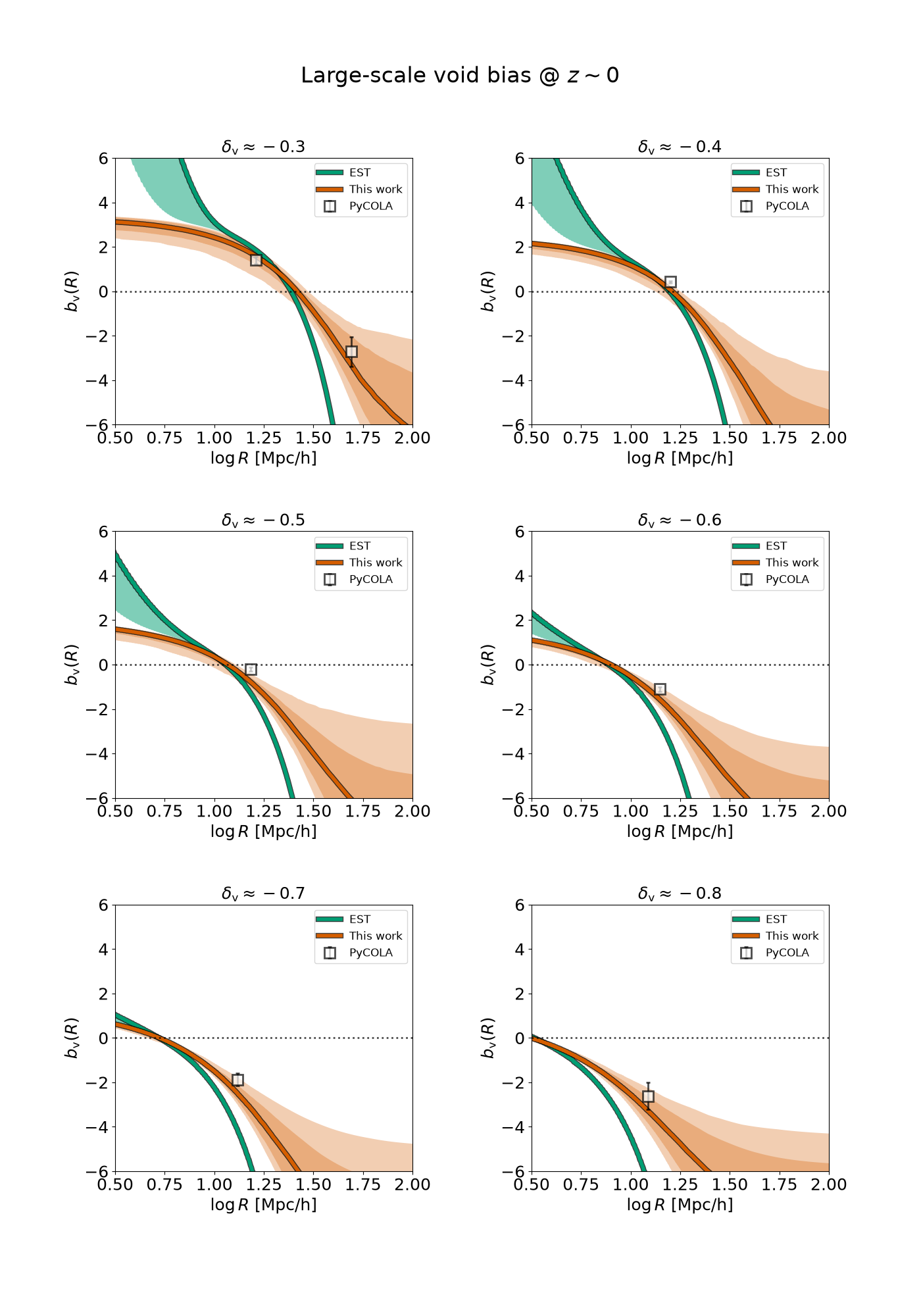}
    \caption{Eulerian large-scale void bias at $z\approx0$ as a function of the radius for nonlinear density thresholds $\delta_{\rm v}\approx -0.3$, $-0.4$, $-0.5$, $-0.6$, $-0.7$, and $-0.8$ (from top left to bottom right). Orange curves and shaded areas show the prediction of our stochastic framework in terms of the median and $68\%-95\%$ credible intervals, propagated from the VSF posteriors. Green curves show the standard excursion set predictions, with the shaded regions bracketing the dependence on the second barrier threshold $\delta_{\rm c}^{\rm L}\in [1.06,1.686]$. The horizontal dotted line marks $b_{\rm v}=0$. Estimates of the bias from our \texttt{PyCOLA} simulations are displayed by squares (these data have not been fitted upon).}
    \label{fig|Voids_bias}
\end{figure}

\begin{figure}[t!]
    \centering \includegraphics[width=0.85\textwidth]{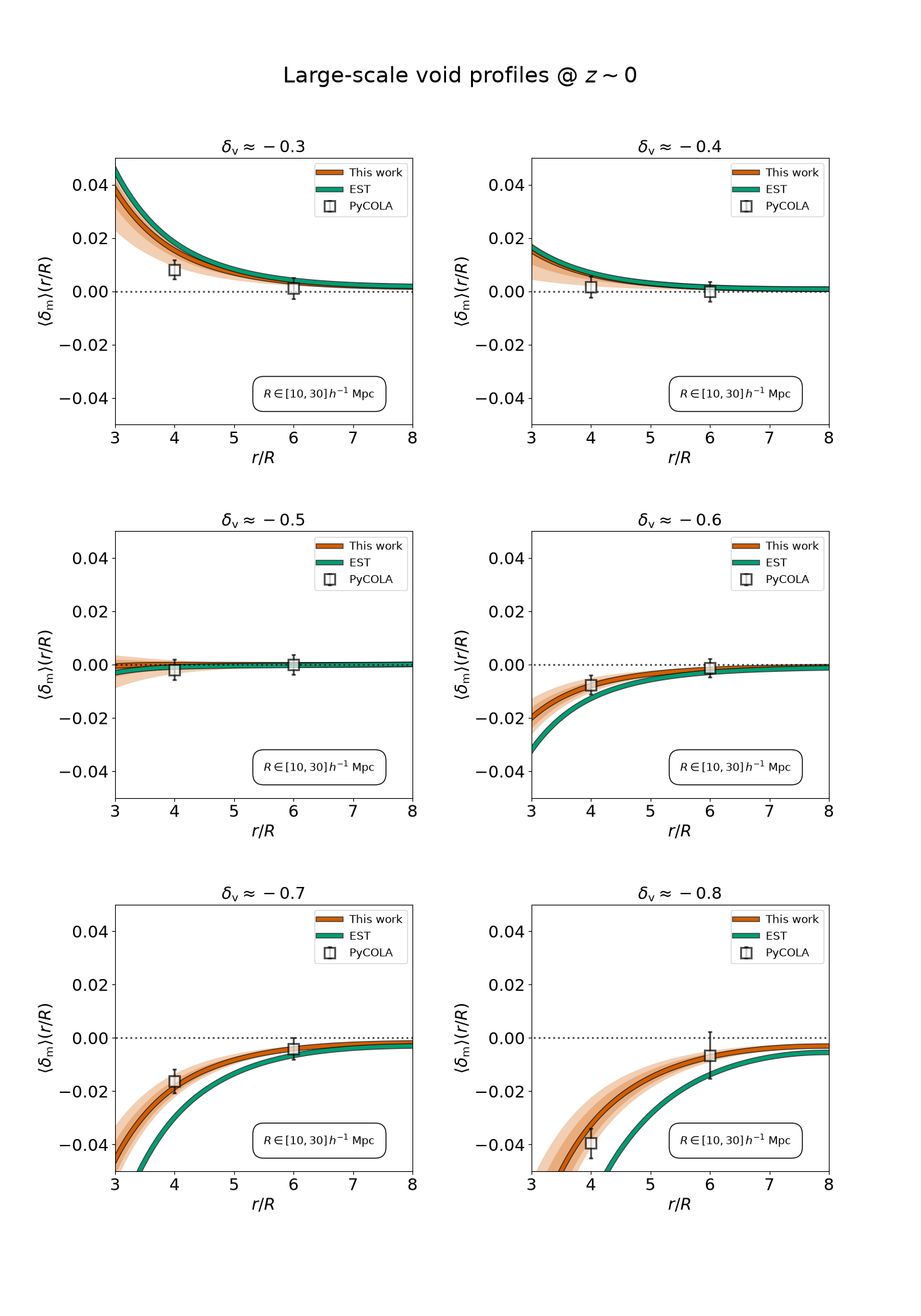}
    \caption{Eulerian large-scale void density profiles at $z\approx 0$ for nonlinear density thresholds $\delta_{\rm v}\approx-0.3$, $-0.4$, $-0.5$, $-0.6$, $-0.7$, and $-0.8$ (from top left to bottom right), shown as a function of the scaled separation $r/R$ averaged over the void population with radii $R\, [h^{-1}{\rm Mpc}]\in[10,25]$. Orange curves and shaded area show the prediction of our stochastic framework in terms of the medians and $68\%-95\%$ credible intervals, propagated from the VSF posteriors. Green curves show the analogous excursion set predictions; the dependence of the latter on the second barrier threshold $\delta_{\rm c}^{\rm L}\in [1.06,1.686]$ is negligible. The horizontal dotted line marks $\langle\delta_{\rm m}\rangle=0$. Estimates of the profile from our \texttt{PyCOLA} simulations are displayed by squares (these data have not been fitted upon).}\label{fig|Voids_profile}
\end{figure}

\subsection{Large-scale bias and density profiles}
\label{sec|results_bias_profiles}

Figure~\ref{fig|Voids_bias} compares the resulting Eulerian linear bias with the simulation estimates from the void--matter cross-spectrum. We stress that these measurements are not included in the VSF likelihood. The simulation points follow the predicted transition from positive or weak bias for small, shallow voids to increasingly negative bias for larger and deeper objects, and are broadly consistent with the stochastic posterior bands over the sampled radial range. This agreement indicates that the leading peak-background-split response associated with the shift of $\nu_{\rm v}$ provides an adequate description at the present level of precision, although additional environmental responses of the stochastic parameters cannot be excluded.

The standard excursion-set predictions tend to decrease more rapidly with radius. This different large-radius behavior follows directly from the corresponding VSF tails. For $\lambda<1$, the stochastic prediction approaches the finite asymptotic value
$b_{\rm v}(\nu_{\rm v}\rightarrow\infty)=1-(1+\lambda)/[(1-\lambda)\,|\delta_{\rm v}^{\rm L}|]$,
whereas the Gaussian cutoff of the standard excursion-set VSF drives the bias toward increasingly large negative values. We do not attempt to extend the effective moving-barrier model of \cite{Verza2024} to the bias, and restrict its comparison to the VSF.

Figure~\ref{fig|Voids_profile} showcases the large-scale void--matter density profile. The stacked simulation points display the expected threshold sequence: the outer environment is positive for the shallowest catalog, close to neutral at intermediate thresholds, and increasingly underdense for the deepest populations. The stochastic curves reproduce this change of sign and are consistent with the measurements within the propagated VSF uncertainty. No profile parameter has been adjusted. The standard excursion-set prediction is similar where the two bias models agree, but becomes systematically more negative for the deepest selections. As for the bias, we do not attempt here to extend the effective moving-barrier prescription of \cite{Verza2024} to this observable. We show only the normalized radial range where the linear bias model is expected to hold; our analysis is not intended to describe the void interior or the compensation ridge.

The relatively broad credible regions of the bias and density-profile
predictions deserve some comment. They do not reflect a poor description
of the VSF, but arise mainly from the nonlinear propagation of the VSF
parameter posterior to these derived observables. In particular, the bias
depends on the logarithmic slope of the VSF and is
therefore more sensitive than the abundance itself to residual degeneracies
among the stochastic parameters. This sensitivity is especially pronounced
for the deeper void samples, for which $\lambda$ approaches unity: in the
large-$\nu_{\rm v}$ limit,
$\partial b_{\rm v}/\partial\lambda\propto(1-\lambda)^{-2}$ applies.
The density-profile prediction inherits this uncertainty through
$\delta_{\rm v}\approx b_{\rm v}\xi_{\rm mm}$. Thus the broad propagated
bands are a natural consequence of parameter covariance and of the
sensitivity of the derived clustering observables, rather than an indication
of a comparably large uncertainty in the fitted VSF itself.

Together, Figures~\ref{fig|Voids_bias} and \ref{fig|Voids_profile} provide a nontrivial
complementary predictive test using observables not included in the VSF likelihood. The parameters are determined solely from a one-point
abundance (i.e., the VSF), yet they predict two-point clustering observables with no further
calibration. This substantially reduces the possibility that the improved VSF fit is merely a flexible interpolation of the counts.

\section{Discussion}\label{sec|discussion}

This Section is meant to offer a critical discussion of our main findings.

\subsection{Fat tails from nonlinear diffusion}

The controlled threshold sequence is the key diagnostic of the present work. As the void selection becomes shallower, the measured VSF develops an
increasingly extended large-radius tail. Within the stochastic framework this
trend is associated primarily with the probability dependence of the
diffusion: $\lambda=1$ yields the Gaussian limiting form, whereas
$\lambda<1$ enhances diffusion in weakly occupied regions of state space and
generates a power-law high-$\nu_{\rm v}$ tail. The comparatively mild
departure of $B_{\rm v}/\nu_{\rm v}$ from unity indicates that the threshold
dependence is not driven mainly by a strong size-dependent modulation of the
stochastic forcing.

The parameter $\lambda$ should be interpreted as an effective mean-field
measure of collective population effects, rather than as a direct proxy for
any single physical process. In particular, the effective diffusion
coefficient should not be identified with the rate of discrete void mergers.
Merging can contribute to the redistribution of the population in void-size
state space, together with environmental interactions, anisotropic expansion,
boundary rearrangements, exclusion, and competition for volume. The parameter
$\lambda$ therefore characterizes the net population dependence of these
coarse-grained couplings rather than the frequency or strength of any
individual mechanism. Toward shallower selections, underdense regions remain
more strongly embedded in and coupled to the surrounding cosmic web, making
such population-level effects potentially more important.

\subsection{Relation to excursion set theory}

The stochastic and excursion-set descriptions provide complementary
coarse-grained views of void statistics. Excursion-set theory follows the
initial density field across smoothing scales and implements void-in-void and
void-in-cloud selection through first crossings. Our construction instead
describes the late-time void population as a stochastic process in physical
time and derives the abundance from a normalized stationary probability
density. 

The two approaches are not statistically independent, since both ultimately
are based on the same cosmological density field, but they retain different
information. In excursion-set theory, a stochastic trajectory describes the
initial density contrast as the smoothing scale is varied, so correlations
between scales are explicit. In the present framework,
$\sigma(R_{\rm L})$ enters through the mapping between void scale and
$\nu_{\rm v}$, whereas stochastic trajectories describe the effective
population evolution in physical time and are not identified with the initial
enclosed-density profiles of individual Lagrangian regions. The white-noise
approximation therefore refers to this coarse-grained late-time dynamics, not
to the correlations of the primordial density field across smoothing scales.

More flexible excursion-set constructions can accommodate threshold-dependent
void statistics through correlated trajectories and effective moving barriers
\cite{Verza2024}. In such approaches, the additional freedom is encoded in
the Lagrangian selection and barrier prescription. The stochastic construction
provides a complementary description in which the physical void threshold is
kept fixed and the extended large-radius tail is instead generated through
probability-dependent diffusion. The two approaches need not be mutually exclusive. A future multiscale description could combine an excursion-set characterization of the initial conditions with a time-dependent stochastic evolution, thereby retaining
scale correlations and memory effects that are coarse-grained out in the
present Markovian treatment.

\subsection{Entropy and collective effects}

The variational derivation in Appendix~\ref{app|entropy} associates the
stationary solution of our stochastic framework with the Tsallis information entropy
$S_\lambda=(\int{\rm d}\nu_{\rm v} \bar{\mathcal P}_{\rm v}^{\lambda}-1)/(1-\lambda)$.
For statistically independent subsystems this entropy obeys a pseudo-additive
composition rule. For $\lambda<1$, the additional
term is positive for positive entropies, corresponding to super-additivity.  We
regard this as a compact statistical characterization of collective behavior
in void-size state space.

The simultaneous trends of $\lambda$, $S_\lambda$, and $\langle{\cal D}_{\rm eff}\rangle$ provide an internally consistent picture. Toward shallow thresholds, the departure from extensivity grows and the population-averaged diffusion is enhanced.  This connection follows directly from the nonlinear Fokker-Planck structure and is not added as a separate fit. It would be interesting to determine whether analogous entropy diagnostics can be measured from merger trees or transition probabilities between void-size bins, which would test the time-domain interpretation more directly than the stationary abundance alone.

\subsection{Limitations and future developments}

Our strongest statements apply to matter voids whose enclosed nonlinear density
is fixed explicitly.  In this case $\delta_{\rm v}^{\rm L}$ is not a nuisance
parameter and the inferred nonlinear diffusion cannot be traded against an
arbitrary barrier rescaling.  The watershed comparison in Appendix \ref{app|watershed} further demonstrates a degree
of robustness for shallow matter basins, but it does not establish a universal
mapping for tracer-defined watershed catalogs.  Galaxy bias, sparse sampling,
survey boundaries, redshift-space distortions, and the use of an irregular
Voronoi volume can all alter both the normalization and the characteristic
radius of an observed VSF. Current observational analyses therefore often fit
an effective void threshold or calibrate a tracer-to-matter relation on mocks
\cite{Contarini2023,Song2025}. Applying $\lambda$ to real survey catalogs with the same physical interpretation as here will require this mapping to be calibrated first as a function of void selection threshold.

Further limitations of our analysis should be kept in mind. We assume a standard
$\Lambda$CDM cosmology and rely on COLA-based simulations; full $N$-body runs
with higher mass/force resolution and larger box sizes will be important to establish the smallest trustworthy radius and to test more stringently the large-radius
tail. Extending the simulation suite to non-standard cosmologies and
modified-gravity scenarios would also provide a valuable assessment for the
generality of the framework. A particularly useful next step would be a
time-resolved analysis in which void populations are followed across simulation
snapshots and the conditional moments of the finite increments
$\Delta\nu_{\rm v}$ are measured over intervals $\Delta\ln D$, thereby
allowing the effective drift and diffusion coefficients to be estimated
directly. Such measurements would provide an empirical test of the stochastic
dynamics and would also allow possible finite-memory effects to be quantified.
They would further help clarify the physical origin of the threshold dependence
encoded by $\lambda$. Additional future developments
include extending the stochastic description to a time-dependent nonlinear
Fokker--Planck equation, calibrating matter-to-tracer mappings with realistic
galaxy mocks, and combining abundance, cross-clustering, lensing, and velocity
information within a common likelihood. 

\section{Summary and conclusions}\label{sec|conclusions}

We have developed a description of the void population in which the
peak-height variable evolves stochastically in physical cosmic time and the diffusion
amplitude can depend nonlinearly on the probability density itself. The
associated nonlinear Fokker-Planck equation admits an analytic stationary
solution. Its normalization defines a volume-weighted Lagrangian probability
measure and naturally motivates a volume-conserving mapping equivalent to the
Vdn prescription for the Eulerian size function. A peak-background split then
predicts the large-scale void bias, while linear void--matter clustering
determines the corresponding outer matter density profile.

\begin{tcolorbox}[colback=gray!8,colframe=black,
title={Our main findings can be summarized as follows.}]

\begin{itemize}

\item Across the controlled sequence of nonlinear void thresholds
$\delta_{\rm v}\in[-0.8,-0.3]$, the simulated VSF evolves systematically
from a relatively steep large-radius decline for deep voids to an increasingly
extended tail for shallower selections.

\item The nonlinear stochastic solution provides a good description of the VSF
over the fitted radial and threshold ranges. The state-dependent modulation of
the stochastic forcing remains mild, whereas $\lambda$ shows a clear threshold
dependence and departs most strongly from unity for shallow voids.

\item The same trend is reflected in the population-averaged diffusion strength
and in the Tsallis information entropy, associating shallow void populations
with stronger probability-dependent diffusion and, within the mean-field
interpretation of the model, a greater role of collective population effects.

\item At fixed $\delta_{\rm v}\approx-0.3$, separate fits at
$z\approx0$, $0.5$, and $1$ yield compatible stochastic-parameter posteriors.
Within the precision of the present simulations, most of the VSF evolution is
accounted for by the growth-factor dependence in $\nu_{\rm v}$, supporting
the stationary approximation over the explored redshift interval.

\item Parameters calibrated solely on the VSF also predict the large-scale void
bias and outer density profile consistently with the simulation measurements. A watershed-based robustness test likewise recovers the broad shallow-threshold abundance and its extended large-radius tail.

\end{itemize}

\end{tcolorbox}

The present stochastic framework should thus be regarded as an effective
population theory for threshold-defined matter voids. Its central phenomenological result is the increasing importance of probability-dependent diffusion as the void selection becomes shallower, which within the mean-field interpretation of the model points to a growing role of collective population effects. Establishing whether the same stochastic framework can be applied to observed galaxy voids will require a calibrated mapping between tracer-defined watershed radii and matter-density thresholds. With such a
calibration, the joint use of void counts, clustering, density profiles, and
velocity field could provide a direct route to testing the stochastic dynamics of
the cosmic web.

\appendixtitles{yes}
\appendix
\setcounter{section}{0}
\setcounter{subsection}{0}
\setcounter{subsubsection}{0}
\renewcommand{\thesection}{\Alph{section}}
\renewcommand{\thesubsection}{\Alph{section}.\arabic{subsection}}
\setcounter{equation}{0}
\renewcommand{\theequation}{A\arabic{equation}}

\section{Void size function from excursion set theory}\label{app|EST}

In this Appendix we summarize the excursion-set prescriptions used as reference comparisons throughout this paper. We first review the standard two-barrier construction for the Lagrangian abundance of cosmic voids and the commonly adopted mappings to Eulerian space, following \cite{Sheth2004,Jennings2013}. We then summarize the effective moving-barrier extension of \cite{Verza2024}, which incorporates correlated trajectories and a threshold-dependent barrier calibrated on simulated Lagrangian void populations.

\subsection{The two-barrier excursion set model}\label{app|barrier}

In the standard excursion set picture, a void is associated with a random walk of the linear density contrast executed as a function of the smoothed variance, which first crosses a negative threshold barrier $\delta_{\rm v}^{\rm L}<0$. The first-crossing requirement automatically accounts for the void-in-void process, namely the possibility that an underdense region on a given scale is embedded within a larger underdensity. In contrast to the corresponding halo problem, void formation requires a second barrier. A small underdense region may lie within a larger-scale over-density which subsequently collapses and suppresses the void. This void-in-cloud process is incorporated by requiring that the trajectory cross the void barrier $\delta_{\rm v}^{\rm L}$ before crossing the positive barrier $\delta_{\rm c}^{\rm L}$ associated to halo collapse. The resulting problem is therefore a two constant-barrier first-crossing problem, which can be solved analytically.

Following \cite{Sheth2004}, it is useful to introduce 
\begin{equation} 
{\mathcal D}_{\rm v} \equiv \frac{|\delta_{\rm v}^{\rm L}|} {\delta_{\rm c}^{\rm L} +|\delta_{\rm v}^{\rm L}|} \qquad x_{\rm v}  \equiv \frac{{\mathcal D}_{\rm v}}{\nu_{\rm v}}  
\end{equation}  
so that the exact two-barrier multiplicity function can be written as  
\begin{equation} 
\nu_{\rm v} \mathcal{P}_{\rm v} = 2\sum_{j=1}^{\infty} \exp\left[ -\frac{(j\pi x_{\rm v} )^2}{2} \right]\, j\pi x_{\rm v}^2 \sin(j\pi{\cal D}_{\rm v})\; .
\end{equation}  
For numerical calculations, the infinite series may be replaced by the piecewise approximation proposed by \cite{Jennings2013}, to read \begin{equation} 
\nu_{\rm v} \mathcal{P}_{\rm v}(\nu_{\rm v}) \approx \begin{cases} 
\displaystyle \sqrt{\frac{2}{\pi}}\,\nu_{\rm v}\, e^{-\nu_{\rm v}^2/2}, & x_{\rm v} \leq 0.276 , \\ 
\\
\displaystyle 2\sum_{j=1}^{4} e^{-(j \pi x_{\rm v})^2/2}\, j\pi x_{\rm v}^2 \sin(j\pi{\cal D}_{\rm v}), & x_{\rm v}  > 0.276 , 
\end{cases}  
\end{equation} 
which provides an accurate representation of the exact solution over the parameter range relevant for the standard two-barrier model. The positive barrier $\delta_{\rm c}^{\rm L}$ regulates the void-in-cloud suppression and therefore affects predominantly the abundance of small voids. Common choices range from the linear threshold associated with spherical turnaround
$\delta_{\rm c}^{\rm L}\approx 1.06$ to the spherical-collapse value $\delta_{\rm c}^{\rm L}\approx 1.686$. 

The corresponding Lagrangian void size function is  
\begin{equation} 
\frac{{\rm d}n_{\rm v}^{\rm L}} {{\rm d}\ln R_{\rm L}} = \frac{\nu_{\rm v}\,\mathcal{P_{\rm v}}} {V(R_{\rm L})} \frac{{\rm d}\ln\nu_{\rm v}} {{\rm d}\ln R_{\rm L}}  
\end{equation}  
where $V(R_{\rm L})\equiv 4\pi\,R_{\rm L}^3/3$. 

\subsection{Effective moving-barrier excursion set model}\label{app|Verza}

A more flexible excursion-set description has recently been developed by
\cite{Verza2024}, who use an effective moving barrier to incorporate the
statistical information associated with correlated trajectories and the
special Lagrangian locations of void centers. For a top-hat smoothed linear density field $\delta_S$, let $S\equiv \langle\delta_S^2\rangle=\sigma^2$ and $D(S)\equiv \left\langle \delta_S'^2 \right\rangle$ with 
$\delta'_S\equiv {\rm d}\delta_S/{\rm d}S$. Defining the correlation coefficient 
\begin{equation}
\Gamma_{\delta\delta}(S)
\equiv S\,D(S)-\frac{1}{4},
\end{equation}
an approximation to the first-crossing distribution can be written as
\begin{align}\label{eq|Verza_fS}
f(S) \simeq & \frac{e^{-B_S^2/2S}}{\sqrt{2\pi S}}\times
\Bigg\{
\sqrt{\frac{\Gamma_{\delta\delta}}{2\pi S}}\,
e^{-\frac{S}{2\Gamma_{\delta\delta}}
\left(
\frac{B_S}{2S}-B'_S
\right)^2}+\frac{1}{2}
\left(
\frac{B_S}{2S}-B'_S
\right)
\Big\{
1+
{\rm erf}\Big[
\sqrt{\frac{S}{2\Gamma_{\delta\delta}}}
\Big(
\frac{B_S}{2S}-B'_S
\Big)
\Big]
\Big\}
\Bigg\}
\end{align}
where $B_S$ is an effective moving barrier and
$B'_S\equiv {\rm d}B_S/{\rm d}S$.
This expression corresponds to the small-$S$ limit of the full numerical solution presented in \cite{Verza2024}, and it is appropriate for voids with intermediate and large radii; in particular, it is sufficient for the radial range over which we display this model as a reference in Figure~\ref{fig|VSF_z0}. Since
$S=\sigma^2$ and $\nu_{\rm v}=|\delta_{\rm v}^{\rm L}|/\sigma$, the above
multiplicity function can be expressed in our convention as
$\nu_{\rm v}\mathcal P_{\rm v}(\nu_{\rm v})=2S\,f(S)$.

The effective moving barrier is parametrized by \cite{Verza2024} as
\begin{equation}
B(S) = a \left[1+\left(\frac{b}{\sqrt{S}}
\right)^c \right],
\end{equation}
and the related parameters were calibrated against the Lagrangian VSFs measured in the initial conditions of the DEMNUni simulations. Their dependence on the linear void threshold, extrapolated to $z=0$, is well described by
\begin{equation}
a \approx 0.517\,|\delta_{\rm v}^{\rm L}|-0.089, \qquad b \approx 0.098\,|\delta_{\rm v}^{\rm L}|+0.103,
\qquad c \approx 0.87.
\label{eq|Verza_parameters}
\end{equation}
Thus, unlike the standard constant-barrier construction, the effective moving barrier
is not identified with the physical threshold $\delta_{\rm v}^{\rm L}$ that
defines the void population, but introduces an additional calibrated
scale and threshold dependence.

\subsection{Lagrangian to Eulerian mapping}\label{app|mapping} 

The excursion set calculation above predicts the abundance of underdense regions as a function of their Lagrangian radius $R_{\rm L}$. A prescription for their nonlinear expansion is therefore required before comparison with void radii measured in the evolved density field. Mass conservation for a spherical top-hat perturbation gives 
\begin{equation} 
\frac{R_{\rm L}}{R} \approx \left( 1-\frac{\delta_{\rm v}^{\rm L}}{C} \right)^{-C/3} \equiv (1+\delta_{\rm v})^{1/3} 
\end{equation} 
with $C\approx 1.594$; e.g., at the conventional shell-crossing epoch $\delta_{\rm v}^{\rm L}\approx -2.8$ one has $R/R_{\rm L}=1.71$ and $\delta_{\rm v}\approx -0.8$.

The original Sheth \& Van de Weygaert (SVdW) prescription to convert the VSF from Lagrangian to Eulerian coordinates assumes that the comoving number density of voids is conserved during their nonlinear expansion. Thus a Lagrangian void of radius $R_{\rm L}$ is mapped into an Eulerian void of radius $R$ without changing the differential number of objects, i.e. ${\rm d}n_{\rm v} = {\rm d}n_{\rm v}^{\rm L}$. The Eulerian size function is therefore  
\begin{equation} 
\frac{{\rm d}n_{\rm v}}{{\rm d}\ln R} = \left. \frac{{\rm d}n_{\rm v}^{\rm L}} {{\rm d}\ln R_{\rm L}} \frac{{\rm d}\ln R_{\rm L}} {{\rm d}\ln R} \right|_{R_{\rm L}(R)} \quad [{\rm SVdW}]. 
\end{equation} 

Although straightforward, this prescription may lead to a well-known problem. Since each void expands while its comoving number density is kept fixed, the total Eulerian volume assigned to the void population can exceed the volume of the Universe. 
To avoid this inconsistency, \cite{Jennings2013} proposed the volume-conserving or Vdn prescription. Rather than conserving the number of voids during the Lagrangian-to-Eulerian evolution, the Vdn model requires conservation of the total volume fraction, 
$V(R)\,{\rm d}n_{\rm v} = V(R_{\rm L})\,{\rm d}n_{\rm v}^{\rm L}$. Then the Eulerian abundance becomes 
\begin{equation}\label{eq|VSF_EST}
\frac{{\rm d}n_{\rm v}}{{\rm d}\ln R} = \frac{V(R_L)}{V(R)}\left. \frac{{\rm d}n_{\rm v}^{\rm L}} {{\rm d}\ln R_{\rm L}} \frac{{\rm d}\ln R_{\rm L}} {{\rm d}\ln R} \right|_{R_{\rm L}(R)}\quad [{\rm Vdn}]\; ;
\end{equation}
this expression has been shown to reproduce the outcomes of $N$-body simulations much better than the SVdW proposal. 

It is worth noting that the normalization problem motivating the Vdn
prescription is not an unavoidable consequence of number conservation itself,
but also depends on the shape of the Lagrangian multiplicity function. In fact,  
\cite{Verza2024} point out that their effective moving barrier Lagrangian solution can be mapped to Eulerian space via number-conservation without incurring in normalization issues. In Figure~\ref{fig|VSF_z0} we therefore retain the original number-conserving mapping when displaying the effective moving barrier prediction of \cite{Verza2024}.

\renewcommand{\thefigure}{B\arabic{figure}}
\setcounter{figure}{0}

\begin{figure}[t!]
    \centering
    \includegraphics[width=\textwidth]{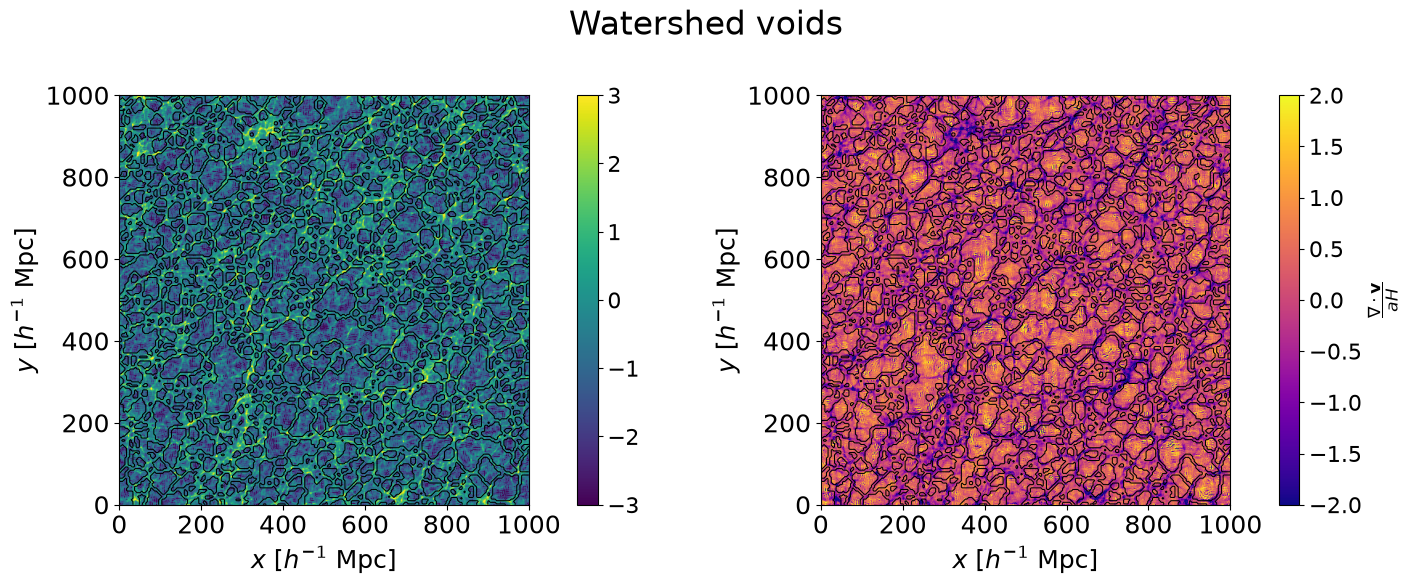}\\
    \includegraphics[width=0.7\textwidth]{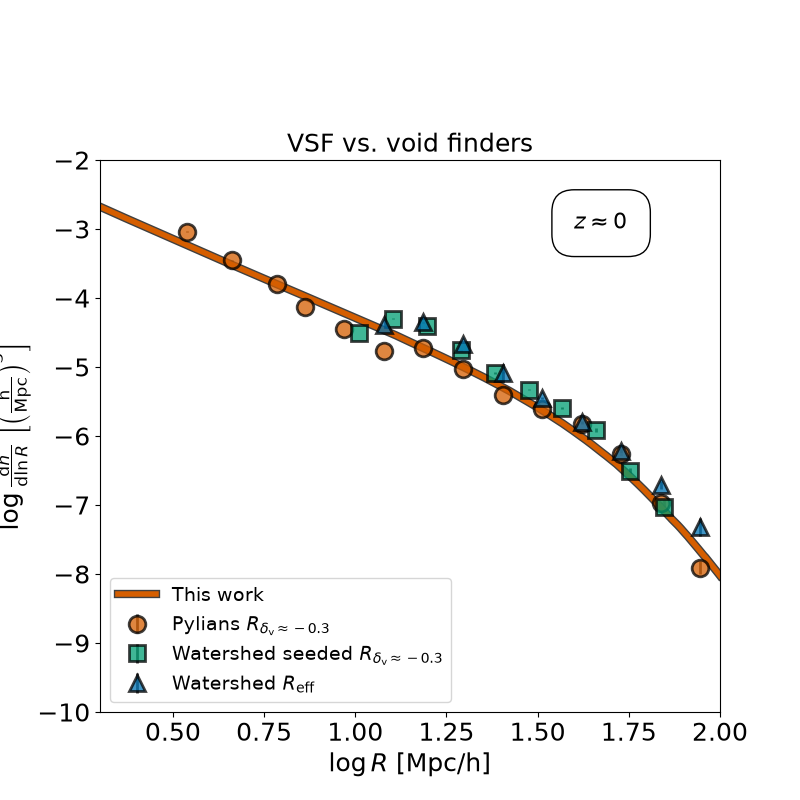}\\
    \caption{Comparison between spherical underdensity and watershed void definitions at $z\approx 0$. The upper panels show the density field $\ln(1+\delta)$ (left) and normalized velocity divergence $\nabla\cdot{\bf v}/aH$ (right) in the same \texttt{PyCOLA} simulation, with the boundaries of the void basins identified by the watershed algorithm overlaid. The lower panel compares the corresponding VSFs obtained using three definitions: spherical underdensity voids identified directly with \texttt{Pylians} at $\delta_{\rm v}\approx -0.3$ (orange circles); pure watershed voids, characterized by the effective radius $R_{\rm eff}=(3V/4\pi)^{1/3}$ in terms of their irregular volume $V$ (blue triangles); and a hybrid construction in which watershed centers are used as seeds and a spherical radius is grown until the enclosed density reaches $\delta_{\rm v}\approx -0.3$ (green squares). The orange solid curve shows the best-fitting stochastic VSF obtained for the \texttt{Pylians} spherical void catalog (same as in Figure \ref{fig|VSF_z0}).}
    \label{fig|voids_watershed}
\end{figure}

\section{Watershed robustness test}
\label{app|watershed}

In this Appendix we test the sensitivity of the simulated VSF to the assumptions entering our primary
spherical-void selection. To this purpose, we apply a periodic watershed segmentation to one of our simulations at $z\approx 0$. The density field is block-averaged
onto a $256^3$ grid and smoothed with a Gaussian kernel of width one watershed
cell, solely for the purpose of defining the topology. Local minima with
smoothed matter density contrast $\delta_{\rm m}<-0.3$ are used as markers. Elementary basins are
identified using nearest-neighbor connectivity and neighboring regions,
including those across the periodic boundaries, are merged whenever their
saddle density lies below a prescribed $\delta_{\rm merge}$.  
This merging threshold controls the hierarchical
aggregation of elementary watershed basins and is conceptually distinct from the enclosed-density threshold $\delta_{\rm v}=-0.3$ defining the spherical catalog. We have verified that reasonable variations of $\delta_{\rm merge}\in [-0.5,-0.7]$ affect little the detailed watershed abundance.

Each resulting basin is characterized by its irregular volume $V_{\rm ws}$ and by the corresponding effective radius
\begin{equation}
R_{\rm eff}\equiv \left(\frac{3V_{\rm ws}}{4\pi}\right)^{1/3}~.
\end{equation}
We then construct two watershed-based VSFs. The first uses $R_{\rm eff}$
directly. In the second, hybrid construction, the deepest constituent minimum of each merged basin is adopted as the void center and a sphere is grown around it until the mean enclosed matter contrast reaches $\delta_{\rm v}=-0.3$. The latter retains the centering information supplied by the watershed while restoring the same physical radius definition adopted for our primary spherical catalog. This exercise is intended only as a robustness test at the shallow threshold and is not used to recalibrate the stochastic parameters.

Figure~\ref{fig|voids_watershed} illustrates the outcome. The upper panels show the
density and velocity-divergence fields of the selected realization, with the
watershed boundaries superimposed. The identified basins trace the extended
underdense regions and their associated coherent outflows, while naturally
displaying strongly non-spherical shapes. The lower panel compares the VSFs
obtained from the primary spherical finder, from the effective watershed radii
$R_{\rm eff}$, and from the hybrid construction. The two watershed-based
estimates remain close to the spherical-underdensity result over the resolved
radius range, although modest differences are present around intermediate
sizes. In particular, restoring the fixed enclosed-density definition around
watershed-selected centers produces a VSF very similar to that obtained from
the primary catalog. This indicates that the extended abundance of large,
shallow voids found in our analysis is not primarily driven by the spherical
centering prescription or by the assumed void shape.

\section{Non-extensive entropy and variational principle}\label{app|entropy}

In this Appendix we show how to derive the stationary solution $\bar{\mathcal{P}}$ as expressed by Equation (\ref{eq|fokkersol_nonlinear}) from a variational principle, and how to define an appropriate entropy form associated with it. 

Consider the non-linear Fokker-Planck equation written in the form  used in the main text for the void population (hereafter we avoid the subscript '${\rm v}$' for notational economy):
\begin{equation}\label{eq|app_fokker}
\left\{
\begin{aligned}
& \partial_t{\mathcal P}(\nu,t)  = \left|\frac{\dot D}{D}\right|\partial_{\nu}{\mathcal J}(\nu,t)\\
\\
&{\mathcal J} = {\mathcal P}^{(\lambda-1)/2} \frac{\nu}{B(\nu)} \partial_{\nu}
\left[{\mathcal P}^{(\lambda-1)/2} \frac{\nu}{B(\nu)} {\mathcal P}\right]+ \nu{\mathcal P}\;.
\end{aligned}
\right.
\end{equation}
We define a functional of $\mathcal{F}[\mathcal{P}]$, namely a generalized free energy:
\begin{equation}\label{eq|freenergy}
\mathcal{F}[\mathcal{P}] = \int{\rm d}\nu\, \left\{\phi(\nu)\,\mathcal{P}(\nu,t)-T\, \left[\cfrac{\nu}{B(\nu)}\right]^\alpha\,s[\mathcal{P}(\nu,t)]\right\}~;
\end{equation}
here both the 'potential' function $\phi(\nu)$ and the constants $T$ and $\alpha$ are to be determined. Moreover, we wish to determine $s[\mathcal{P}]$, which is an 'entropy' functional of $\mathcal{P}$ such that $s''[\mathcal{P}]\leq 0$ and $s[0]=s[1]=0$, with the prime indicating the total derivative of $s$ with respect to its functional argument $\mathcal{P}$. 
We impose the system to satisfy the Boltzmann H-theorem, which states that $\partial_t{\mathcal{F}}\leq 0$. In the expression
\begin{equation}\label{eq|dfreenergy}
\partial_t \mathcal{F} = \int{\rm d}\nu\, \left\{\phi(\nu)-T\, \left[\cfrac{\nu}{B(\nu)}\right]^\alpha\,s'[\mathcal{P}(\nu,t)]\right\}\, \partial_t \mathcal{P}(\nu,t)~
\end{equation}
we use the first of Equation (\ref{eq|app_fokker}) and integrate by parts to obtain
\begin{equation}
\partial_t \mathcal{F} = -\left|\cfrac{\dot D}{D}\right|\, \int{\rm d}\nu\, \partial_\nu\,\left\{\phi(\nu)-T\, \left[\cfrac{\nu}{B(\nu)}\right]^\alpha\,s'[\mathcal{P}(\nu,t)]\right\}\, \mathcal{J}(\nu,t)~.
\end{equation}
Taking the derivative and using the second of Equation (\ref{eq|app_fokker}), the above expression can be written as
\begin{equation}\label{eq|curly}
\begin{aligned}
\partial_t \mathcal{F} =  -\left|\cfrac{\dot D}{D}\right|\, \int{\rm d}\nu\, \left[\cfrac{\nu}{B(\nu)}\right]^{\alpha+2}\,& \mathcal{P}\,
\left\{\left[\cfrac{\nu}{B(\nu)}\right]^{-\alpha}\,{\rm d}_\nu\phi-\alpha\,T\,s'[\mathcal{P}]\,{\rm d}_\nu\,\ln \left[\cfrac{\nu}{B(\nu)}\right]-
T\, s''[\mathcal{P}]\, \partial_\nu\,\mathcal{P}\right\}\times\\
& \\
&\times \left\{\cfrac{B^2(\nu)}{\nu}+\mathcal{P}^{\lambda-1}\, {\rm d}_\nu\,\ln \left[\cfrac{\nu}{B(\nu)}\right]+\cfrac{\lambda+1}{2}\,\mathcal{P}^{\lambda-2}\,\partial_\nu\mathcal{P}\right\}~.
\end{aligned}
\end{equation}
Now the H-theorem would hold if the two terms in curly brackets were equal since
\begin{equation}\label{eq|htheo}
\partial_t \mathcal{F} =  -\left|\cfrac{\dot D}{D}\right|\, \int{\rm d}\nu\, \left[\cfrac{\nu}{B(\nu)}\right]^{\alpha+2}\, \mathcal{P}\,\left\{\cfrac{B^2(\nu)}{\nu}+\mathcal{P}^{\lambda-1}\, {\rm d}_\nu\,\ln \left[\cfrac{\nu}{B(\nu)}\right]+\cfrac{\lambda+1}{2}\,\mathcal{P}^{\lambda-2}\,\partial_\nu\mathcal{P}\right\}^2\leq 0~.
\end{equation}
First of all, imposing the equality of the last terms in the two curly brackets of Eq. (\ref{eq|curly}) yields $s''[\mathcal{P}]=-(\lambda+1)\, \mathcal{P}^{\lambda-2}/2\,T$; integrating twice with the boundary conditions $s[0]=s[1]=0$ one obtains
\begin{equation}
s[\mathcal{P}] =\cfrac{\mathcal{P}^\lambda-\mathcal{P}}{1-\lambda}\qquad T =\cfrac{1+\lambda}{2\lambda}~.
\end{equation}

We use now the expression for $s'[\mathcal{P}]$ in the second term of the first curly bracket of Eq. (\ref{eq|curly}), originating a constant plus a term proportional to $\mathcal{P}^{\lambda-1}$. We equate the latter to the second term in the second curly bracket to obtain the algebraic equation $-\alpha\, \lambda=(1-\lambda)/T$, i.e.,
\begin{equation}
\alpha=-2\,\cfrac{1-\lambda}{1+\lambda}~.
\end{equation}
Finally, we equate the remaining terms in the curly brackets of Eq. (\ref{eq|curly}) to obtain the differential equation for the potential function
\begin{equation}
\left[\cfrac{\nu}{B(\nu)}\right]^{2\,(1-\lambda)/(1+\lambda)}\, {\rm d}_\nu\phi-\cfrac{1}{\lambda}\,{\rm d}_\nu\,\ln \left[\cfrac{\nu}{B(\nu)}\right]=\cfrac{B^2(\nu)}{\nu}
\end{equation}
This may be solved trivially to give
\begin{equation}
\phi(\nu) = \cfrac{1+\lambda}{2\,(1-\lambda)\,\mathcal{A}^{1-\lambda}} + \int{\rm d}\nu\,\nu\,\left[\cfrac{B(\nu)}{\nu}\right]^{4/(1+\lambda)}-\cfrac{1+\lambda}{2\, \lambda\,(1-\lambda)}\,\left[\cfrac{B(\nu)}{\nu}\right]^{2\,(1-\lambda)/(1+\lambda)}
\end{equation}
where the first term is an integration constant, written conveniently in terms of the normalization constant of the stationary solution.
In fact, now we can come back to Eq. (\ref{eq|freenergy}) and write explicitly the free energy as:
\begin{equation}\label{eq|expfreenergy}
\begin{aligned}
\mathcal{F}[\mathcal{P}] = \int{\rm d}\nu\, & \left\{\cfrac{1+\lambda}{2\,(1-\lambda)\,\mathcal{A}^{1-\lambda}}\, \mathcal{P} + \mathcal{P}\,\int{\rm d}\nu\,\nu\,\left[\cfrac{B(\nu)}{\nu}\right]^{4/(1+\lambda)} +\right.\\
&\\
& \left.-\cfrac{1+\lambda}{2\, \lambda\,(1-\lambda)}\,\mathcal{P}\,\left[\cfrac{B(\nu)}{\nu}\right]^{2\,(1-\lambda)/(1+\lambda)}-\cfrac{1+\lambda}{2\,\lambda}\,\cfrac{\mathcal{P}^\lambda-\mathcal{P}}{1-\lambda}\,
\left[\cfrac{B(\nu)}{\nu}\right]^{2\,(1-\lambda)/(1+\lambda)}
\right\}~.
\end{aligned}
\end{equation}
It is straightforward to verify that the condition $\delta_{\mathcal{P}} \mathcal{F}=0$, i.e. equating to zero the functional derivative of the free-energy with respect to the probability distribution $\mathcal{P}$ yields the stationary solution of Eq. (\ref{eq|fokkersol_nonlinear}).

Moreover, from the above computation we have derived that the entropy associated with the nonlinear Fokker-Planck equation reads
\begin{equation}
S_\lambda = \int{\rm d}\nu\, s[\mathcal{P}] = \frac{\int{\rm d}\nu\, (\mathcal{P}^\lambda-\mathcal{P})}{1-\lambda} = \frac{\int{\rm d}\nu\, \mathcal{P}^\lambda-1}{1-\lambda}~,
\end{equation}
and so coincides with the Tsallis non-extensive entropy. Note that for general $B(\nu)/\nu$, the entropy contribution entering the free-energy functional carries the state-dependent weight appearing in Equation (\ref{eq|freenergy}).

For statistically-independent subsystems $1$ and $2$ this satisfies the property 
\begin{equation}
S_\lambda(1+2) =S_\lambda(1)+S_\lambda(2)+(1-\lambda)\,S_\lambda(1)\,S_\lambda(2)
\end{equation}
which is indeed meant to describe collective effects. In the limit $\lambda\rightarrow 1$, we recover the usual Boltzmann entropy $S_{\rm B} = -\int{\rm d}\nu\,\mathcal{P}\,\ln\mathcal{P}$ and the canonical additivity property $S_{\rm B}(1+2)=S_{\rm B}(1)+S_{\rm B}(2)$. We caveat that here the word entropy should not be over-interpreted: the probability function $\mathcal{P}$ lives in the void state space, therefore the entropy is meant as an information/statistical quantity related to the stochastic population.

\vspace{6pt}

\authorcontributions{Conceptualization: A.L. and L.D.; methodology: A.L., M.C., B.S.H., T.R.; validation:
M.C., B.S.H., T.R.; writing: A.L. All authors have read and agreed to the published
version of the manuscript.}

\funding{This work has been supported by the Istituto Nazionale di Fisica Nucleare (INFN) via the specific national initiative QGSKY.}

\dataavailability{N/A}

\acknowledgments{We thank the anonymous referees for useful comments and suggestions. We acknowledge C. Carbone for illuminating discussions.}

\conflictsofinterest{The authors declare no conflict of interest.}

\reftitle{References}
\bibliography{ms}

\end{document}